\documentclass[12pt]{article}

\usepackage{setspace}
\usepackage[letterpaper,margin=1in]{geometry}
\usepackage{amsmath,bm}
\usepackage{amsmath,empheq}
\usepackage{amsfonts}
\usepackage{graphicx}
\usepackage{physics}
\usepackage{cases}
\usepackage[font=small]{caption}
\usepackage{subcaption}
\usepackage{amsmath}
\usepackage{enumerate}
\usepackage[table]{xcolor}
\usepackage{verbatim}
\graphicspath{{Figures/}}
\usepackage[numbers]{natbib}
\usepackage{csquotes}
\usepackage{makecell}
\usepackage{rotating}
\usepackage{multirow}
\usepackage{enumitem}
\usepackage{tabularx, booktabs}
\usepackage{textgreek}
\newcolumntype{Y}{>{\centering\arraybackslash}X}
\usepackage{footnote}
\usepackage[bottom]{footmisc}
\makesavenoteenv{tabular}
\makesavenoteenv{table}
\usepackage[export]{adjustbox}
\usepackage{mathrsfs}
\usepackage{color,soul}
\usepackage{booktabs}
\usepackage{floatrow}
\usepackage{tikz}
\usetikzlibrary{decorations.pathreplacing,decorations.pathmorphing}
\usepackage{setspace}
\newfloatcommand{capbtabbox}{table}[][\FBwidth]
\usepackage[toc,page]{appendix}
\usepackage{tikz}
\DeclareRobustCommand\sampleline[1]{%
  \tikz\draw[#1] (0,0) (0,\the\dimexpr\fontdimen22\textfont2\relax)
  -- (2em,\the\dimexpr\fontdimen22\textfont2\relax);%
}
\definecolor{ao(english)}{rgb}{0.0, 0.5, 0.0}
\definecolor{alizarin}{rgb}{0.82, 0.1, 0.26}
\definecolor{aqua}{rgb}{0.0, 0.6, 1.0}
\definecolor{ao}{rgb}{0.0, 0.0, 1.0}

\usepackage{siunitx}
\usepackage{textcomp}
\usepackage{hyperref}
\usepackage[nameinlink]{cleveref}
\usepackage{soul}

\begin{document}

\title{\Large Quantum Finite Element Analysis of Linear Elasticity on Unstructured Meshes: Emulated Accuracy and Fault-Tolerant Resource Estimates}

\author{
\large{Tillman Philo$^\dagger$, Abhishek Arora$^\dagger$
and Caglar Oskay$^{\dagger\ddagger}$\footnote{Corresponding author address: VU Station B\#351831, 2301 Vanderbilt Place, Nashville, TN 37235. Email: caglar.oskay@vanderbilt.edu}} \\ 
	\\
	{$^\dagger$\large Department of Civil and Environmental Engineering} \\ 
	{$^\ddagger$\large Department of Mechanical Engineering} \\ 
	{\large Vanderbilt University} \\
	{\large Nashville, TN 37212} 
}
\date{}
\maketitle
\setstretch{1.3}

\begin{abstract}

Quantum linear system algorithms prepare a state proportional to the solution at a cost polylogarithmic in the system size, but for finite element problems their benefit depends on access to the stiffness operator and on the growth of its condition number. This work presents RAQC-FEM, a framework that connects a finite element discretization to a randomized adiabatic quantum linear solver (RAQC), and evaluates it for two-dimensional elasticity on unstructured meshes. The PHASE algorithm represents the stiffness matrix as a linear combination of Pauli operators, from which the block encoding of the RAQC Hamiltonian and its gate cost per call are derived. The accuracy of the randomized eigenpath traversal is assessed by classical emulation with exact evaluation of each evolution step, and logical-level resources for fault-tolerant execution are estimated. The traversal reproduces the displacement field to within a few percent, with an error set by the number of interpolation steps, which must grow with mesh refinement. Both factors of the fault-tolerant cost grow with the mesh size: the number of calls with the ratio of the 1-norm of the Pauli coefficients to the smallest eigenvalue, and the cost per call with the number of Pauli terms, which grows approximately quadratically with the number of degrees of freedom. Over the meshes considered, the T-count of one solution state grows approximately as the fourth power of the number of degrees of freedom. These results indicate that the representation of the stiffness operator, rather than the condition number alone, determines the cost, and structured block encodings of finite element operators are critical to reducing the cost.

\end{abstract}

\section{Introduction}

Numerical simulation of the response of systems governed by partial differential equations (PDEs) is a cornerstone of modern engineering analysis, underpinning predictive modeling in structural mechanics, heat transfer, fluid dynamics, and many others. The finite element method (FEM) is a common discretization framework for such problems. For linear problems, FEM reduces the governing equations to a linear system $Ku=f$, where the system size is set by the mesh resolution. For large-scale or high-fidelity simulations, the cost of solving this system becomes the dominant computational bottleneck: direct sparse solvers scale as $\mathcal{O}(N^{3/2})$ in two dimensions and $\mathcal{O}(N^2)$ in three dimensions~\cite{george1973nested,lipton1979generalized}, where $N$ is the total number of degrees of freedom. Iterative solvers such as the conjugate gradient method, although more favorable at $\mathcal{O}(N\sqrt{\kappa}\log(1/\epsilon))$ per solve, degrade as the condition number $\kappa({K})$ grows with mesh refinement~\cite{shewchuk1994introduction}. In solid mechanics, several displacement components per node increase $N$, and local refinement around geometric features increases $\kappa(K)$. Quantum linear system algorithms (QLSAs) instead prepare a quantum state proportional to the solution at a cost that is polylogarithmic in $N$ and, for the best current algorithms, linear in $\kappa$ up to logarithmic factors (e.g.,~\cite{childs2017quantum,costa2022discrete}). This scaling assumes efficient access to the matrix and to the right-hand side, and it refers to the preparation of the solution state rather than to the output of the full solution vector~\cite{aaronson2015read}. For finite element problems, $\kappa$ itself grows with $N$, which limits the attainable speedup~\cite{montanaro2016quantum}. Whether a practical advantage remains for refined finite element discretizations once these costs are included is an open question. 

{\sloppy The first QLSA by Harrow, Hassidim and Lloyd~\cite{harrow2009quantum} achieved complexity $\tilde{\mathcal{O}}(\kappa^2 s^2 \mathrm{polylog}(N) / \epsilon)$ for sparse, well-conditioned systems, an exponential improvement in $N$ for the preparation of the solution state. \citet{childs2017quantum} reduced the dependence on $1/\epsilon$ to polylogarithmic by replacing phase estimation with Fourier and Chebyshev series, and the quantum singular value transform (QSVT)~\cite{gilyen2019} includes matrix inversion as a special case of polynomial transformations of block-encoded operators. \citet{subasi2019adiabatic} solved the quantum linear systems problem by a randomized adiabatic eigenpath traversal at cost $\mathcal{O}(\kappa\log\kappa/\epsilon)$, and \citet{costa2022discrete} obtained $\mathcal{O}(\kappa \log(1/\epsilon))$ scaling via a discrete adiabatic theorem. \citet{jennings2023efficient} refined the randomized adiabatic approach with explicit constant-factor query counts and eigenstate filtering, obtaining $\mathcal{O}(\kappa\log(\kappa/\epsilon))$ scaling; this formulation is the one implemented in the present work. A later version of that work~\cite{jennings2025randomized} replaces the Hamiltonian simulation by a quantum walk and attains the $\mathcal{O}(\kappa\log(1/\epsilon))$ scaling of Ref.~\cite{costa2022discrete}. An analysis of the discrete adiabatic solver reports lower constant factors than the randomized adiabatic approach~\cite{costa2025discrete}. QLSAs have also been applied to linear ordinary differential equations~\cite{berry2017linear} and, with adaptive-order finite difference and spectral discretizations, to linear PDEs~\cite{childs2021partial}.\par}

For finite element discretizations of boundary value problems, \citet{montanaro2016quantum} showed that QLSAs can achieve a polynomial, but not exponential, speedup over the conjugate gradient method, which grows with the spatial dimension. On noisy intermediate-scale quantum (NISQ) hardware, variational algorithms have been applied to mechanics problems: the hybrid Variational Quantum Linear Solver (VQLS)~\cite{bravoprieto2023variational} to finite element discretizations of the heat and wave equations~\cite{arora2025finite,trahan2023variational}, plane-strain elasticity~\cite{rao2024performance}, and continuum and truss problems~\cite{xu2025decomposition}; the Variational Quantum Eigensolver to the natural frequencies of beams, trusses and plane-strain continua~\cite{liu2023mechanics}; and a potential-energy-based formulation to hyperelasticity~\cite{kouskiya2026hyperelastic}. Barren plateaus and the absence of convergence guarantees currently limit the scalability of the variational approaches~\cite{wang2021barren}. Fault-tolerant approaches offer an alternative, although their practical impact will likely be limited by hardware constraints for some time. The algorithm of \citet{deiml2025realization} bounds $\kappa(K)$ for second-order elliptic PDEs on Cartesian grids with a BPX multilevel preconditioner and, in any fixed dimension, computes functionals of the solution to a tolerance $\mathtt{tol}$ at a cost of order $\mathtt{tol}^{-1}$, up to logarithmic terms. Qu-FEM, developed by \citet{alkadri2025quantum}, is a block-encoding-based quantum algorithm for elliptic PDEs on Cartesian domains that constructs explicit circuits for the block encodings of the finite element arrays, with gate counts that grow polylogarithmically with the number of degrees of freedom for constant-coefficient problems. {Explicit circuits for block encodings of sparse matrices~\cite{camps2022explicit,sunderhauf2023block}, and decompositions of the discrete Laplacian into a number of unitaries that grows only logarithmically with the number of unknowns~\cite{liu2021variational}, provide alternatives to a decomposition in the Pauli basis.} 

The present work develops RAQC-FEM, a framework that connects a standard finite element discretization of linear elasticity to a randomized adiabatic quantum linear solver, and evaluates it on a two-dimensional elasticity problem on unstructured meshes. The Pauli Hierarchical Assembly on Subdivided Elements for Quantum-Compatible Operator Synthesis (PHASE) algorithm~\cite{Philo:2027a} represents the stiffness matrix as a linear combination of Pauli operators, which defines a block encoding of the stiffness operator. The solver follows the randomized adiabatic algorithm of Ref.~\cite{jennings2023efficient}, referred to here as RAQC. The contributions are as follows. First, the block encoding is constructed as the linear combination of unitaries defined by the PHASE representation, and its T-count and number of logical qubits per call are derived. Second, the PHASE representations of the stiffness matrices are characterized by their number of Pauli terms and the 1-norm of their coefficients, which together determine the cost, and the growth of these measures with the number of degrees of freedom is quantified. Third, the randomized eigenpath traversal without the final filtering step is emulated, with exact classical evaluation of each evolution step, for meshes with $2^5$ to $2^{10}$ free degrees of freedom; its fidelity, which sets the success probability of the complete algorithm, and the state and displacement errors are quantified. Fourth, logical-level resource estimates, namely the number of calls to the block encoding, the number of logical qubits and the T-count, are given for the preparation of one solution state and compared with the cost of a classical sparse direct solver.

The remainder of this paper is organized as follows: Section~\ref{sec:problem-statement} formulates the governing equations and outlines the quantum FEM solution procedure. Section~\ref{sec:phase} summarizes the PHASE algorithm for quantum-compatible representation of the assembled stiffness matrix. Section~\ref{sec:raqc-evaluation} describes the RAQC solver, the block encoding constructed from the PHASE representation, and the Hamiltonian simulation methods. Section~\ref{sec:performance-analysis} presents the numerical studies and the resource estimates. Section~\ref{sec:limitations} discusses the limitations of the study, and Section~\ref{sec:conclusions} summarizes the findings.

\section{Problem Statement}
\label{sec:problem-statement}

\subsection{Finite Element Formulation of Linear Elasticity}
\label{sec:fe-formulation}

Consider a linearly elastic body occupying a domain $\Omega\subset\mathbb{R}^d$, where $d=2$ or $3$, with a Lipschitz boundary $\partial\Omega$. The governing equations of linear elasticity are
\begin{align}
    \nabla\cdot\boldsymbol{\sigma}+\mathbf{b}
    &=\mathbf{0} \qquad \text{in } \Omega,\\
    \boldsymbol{\sigma}
    &=\mathbb{C}:\boldsymbol{\varepsilon}(\mathbf{u}),\\
    \boldsymbol{\varepsilon}(\mathbf{u})
    &=\frac{1}{2}\left(
    \nabla\mathbf{u}+(\nabla\mathbf{u})^\top
    \right),
\end{align}
subject to Dirichlet boundary conditions $\mathbf{u}=\bar{\mathbf{u}}$ on $\partial\Omega_D$ and Neumann boundary conditions $\boldsymbol{\sigma}\mathbf{n}=\bar{\mathbf{t}}$ on $\partial\Omega_N$, where $\partial\Omega=\partial\Omega_D\cup\partial\Omega_N$ and $\partial\Omega_D\cap\partial\Omega_N = \emptyset$. Here, $\mathbf{u}$ denotes the displacement field, $\boldsymbol{\varepsilon}$ is the infinitesimal strain tensor, $\boldsymbol{\sigma}$ is the Cauchy stress tensor, $\mathbf{b}$ is the prescribed body force, and $\mathbb{C}$ is the fourth-order elasticity tensor. For isotropic elasticity, $\mathbb{C}$ is characterized by Young's modulus $E$ and Poisson's ratio $\nu$.

Multiplying the equilibrium equation by a test function $\mathbf{v}\in\mathcal{V}$ and integrating by parts
yields the weak form: find $\mathbf{u}\in\mathcal{U}$ such that
\begin{equation}
    \int_\Omega
    \boldsymbol{\sigma}(\mathbf{u}):
    \boldsymbol{\varepsilon}(\mathbf{v})\,d\Omega
    =
    \int_\Omega \mathbf{v}\cdot\mathbf{b}\,d\Omega
    +
    \int_{\partial\Omega_N}
    \mathbf{v}\cdot\bar{\mathbf{t}}\,d\Gamma,
    \qquad \forall\,\mathbf{v}\in\mathcal{V},
\end{equation}
where $\mathcal{U}$ and $\mathcal{V}$ denote the appropriate and sufficiently regular trial and test spaces incorporating the essential boundary conditions.

Introducing standard finite element shape functions,
the element stiffness matrices and force vectors are
computed as
\begin{equation}
    K_e =
    \int_{\Omega_e} B_e^\top C B_e\,d\Omega,
    \qquad
    f_e =
    \int_{\Omega_e} N_e^\top\mathbf{b}\,d\Omega
    +
    \int_{\partial\Omega_e\cap\partial\Omega_N}
    N_e^\top\bar{\mathbf{t}}\,d\Gamma,
\end{equation}
where $B_e$ is the element strain-displacement matrix,
$C$ is the elasticity matrix in Voigt notation, and
$N_e$ is the matrix of element shape functions.
For standard displacement-based finite elements,
the element stiffness matrices
$K_e\in\mathbb{S}_+^{n_e}$ are symmetric positive
semidefinite, where $n_e$ denotes the number of
degrees of freedom associated with element $e$.

Following the enforcement of essential boundary conditions, the finite element discretization yields the linear system
\begin{equation}
    Ku=f,
    \label{eq:linear-system}
\end{equation}
where $K\in\mathbb{S}_{++}^{N}$ is the global
symmetric positive definite stiffness matrix,
$u\in\mathbb{R}^{N}$ is the vector of unknown
displacement degrees of freedom, and
$f\in\mathbb{R}^{N}$ is the corresponding global
force vector. Here, $N$ denotes the number of
independent degrees of freedom after enforcement
of essential boundary conditions. The positive
definiteness of $K$ follows under sufficient
displacement constraints and the usual assumptions
of a stable finite element discretization and
positive definite material response.

The global stiffness matrix is assembled from
element contributions according to
\begin{equation}
    K=\sum_{e=1}^{n_{\mathrm{el}}}
    L_e^\top K_e L_e,
\end{equation}
where $n_{\mathrm{el}}$ is the number of finite
elements and $L_e\in\{0,1\}^{n_e\times N}$ is
the Boolean mapping from the independent global
degrees of freedom to the local degrees of freedom
of element $e$. For nonhomogeneous essential
boundary conditions, the contributions associated
with prescribed displacements are incorporated
into the reduced global force vector.

The finite element discretization provides the
element stiffness matrices, mesh connectivity,
nodal coordinates, and the mapping of active
degrees of freedom. These quantities constitute
the inputs required by PHASE to construct a Pauli
representation of the stiffness operator without
explicitly assembling the global stiffness matrix.
The resulting representation is subsequently used
by the quantum linear system solver, as described
in the following subsection.

\subsection{Quantum Solution Procedure}
\label{sec:quantum-solution-pipeline}

\begin{figure}
    \centering
    \includegraphics[width=0.99\textwidth]{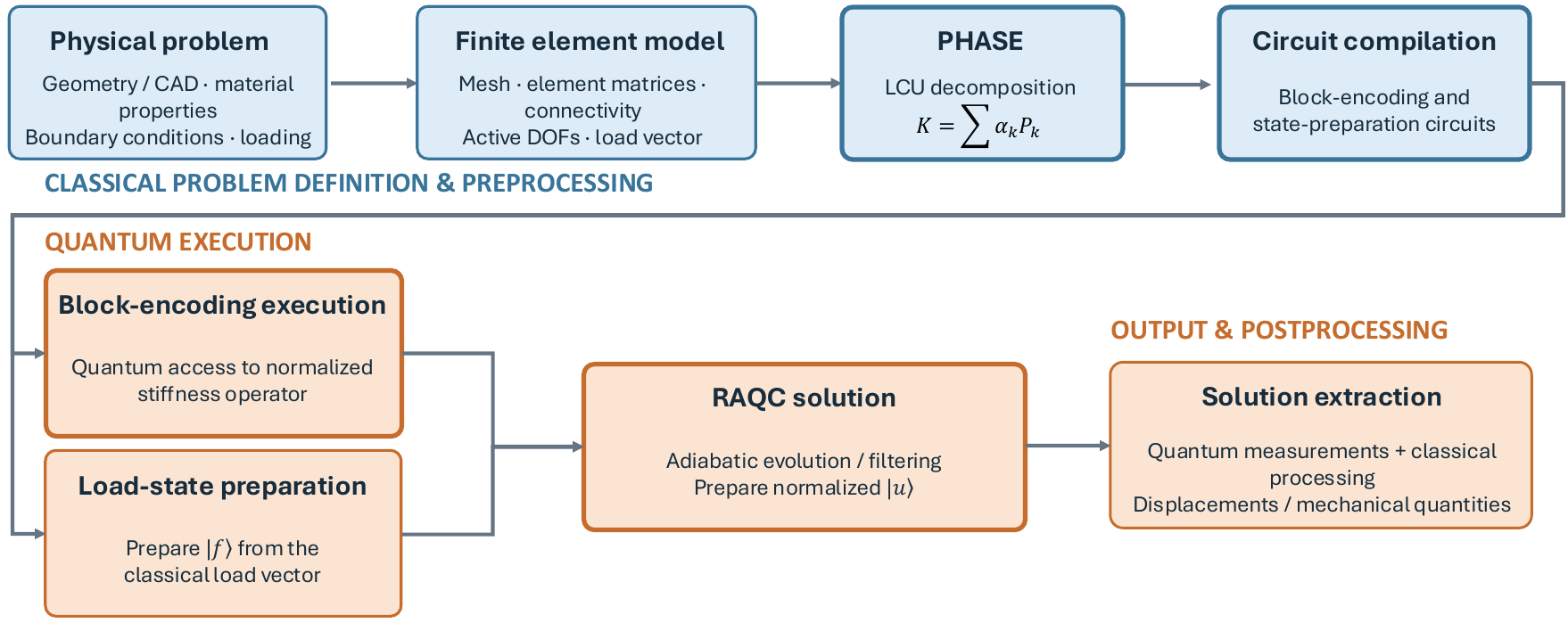}
    \caption{Computational framework for the quantum finite element analysis.}
    \label{fig_quantum_fem_pipeline}
\end{figure}

The proposed solution procedure is illustrated in Fig.~\ref{fig_quantum_fem_pipeline}. Its first stage is a conventional finite element analysis on a classical computer: the geometry, typically a computer-aided design (CAD) model, is discretized, and the element stiffness matrices, the force vector and the degree-of-freedom (DoF) mappings that define the linear system of Eq.~\eqref{eq:linear-system} are computed.

The subsequent steps in the procedure consist of classical preprocessing and circuit construction, followed by quantum execution. Using classical computing, we employ the PHASE algorithm to express the finite element stiffness matrix as a linear combination of Pauli operators~\cite{Philo:2027a}. Let $\mathcal{B}_n=\{I,X,Y,Z\}^{\otimes n}$ denote the set of $n$-qubit Pauli strings, which forms an orthogonal operator basis,
\begin{equation}
K = \sum_{k=1}^{M} \alpha_k P_k,
\qquad P_k \in {\mathcal{B}}_n,
\end{equation}
where $M$ is the number of Pauli terms, $\alpha_k$ are real coefficients, and $n$ is the number of qubits used
to represent the finite element degrees of freedom. The representation requires $n=\lceil\log_2 N \rceil$ qubits. The hierarchical ordering used by PHASE may require a slightly larger register of $n_P\ge n$ qubits as discussed in Section~\ref{sec:phase-ubracket}. PHASE constructs this linear combination of unitaries (LCU) representation from the element-level information and the mesh structure, without assembling the global stiffness matrix (Section~\ref{sec:phase}).

The resulting Pauli representation provides the basis for constructing a block encoding of the stiffness operator. A block encoding embeds a suitably normalized matrix within a larger unitary operator that can be implemented on a quantum computer. In particular, a unitary $U_K$ may be constructed such that
\begin{equation}
(\langle 0^a|\otimes I)U_K(|0^a\rangle\otimes I)
=\frac{K}{\alpha},
\end{equation}
where $a$ denotes the number of ancillary qubits and $\alpha$ is a positive normalization factor. In a standard LCU construction, $\alpha=\sum_{k=1}^{M}|\alpha_k|$ provides a valid normalization. The block encoding used by RAQC is constructed in Section~\ref{sec:raqc-block-encoding}.

The force vector must also be prepared as a quantum state. For a nonzero $f\in\mathbb{R}^N$, amplitude encoding gives
\begin{equation}
|f\rangle =
\frac{1}{\|f\|_{2}}
\sum_{j=0}^{N-1} f_j |j\rangle.
\end{equation}
The cost of preparing $|f\rangle$ depends on the structure of $f$. General methods, such as uniformly controlled rotations~\cite{mottonen2004transformation}, scale with the dimension of the state space, whereas sparse or otherwise structured load vectors, as produced by concentrated forces or distributed boundary tractions, admit cheaper constructions~\cite{Ramacciotti:2024a,Li:2025a,Suresh:2026a}.

The block-encoded operator and the prepared load state provide the inputs required by RAQC. Through randomized adiabatic evolution and associated filtering operations, RAQC prepares a quantum state approximating the normalized solution of the finite element equilibrium equations. The ideal target state is
\begin{equation}
|u\rangle =
\frac{K^{-1}|f\rangle}
{\|K^{-1}|f\rangle\|_2}.
    \label{eq:target-state}
\end{equation}
The algorithmic formulation and the Hamiltonian simulation strategies considered in this work are described in Section~\ref{sec:raqc-evaluation}.

The final stage of the computational procedure involves extracting quantities of mechanical interest from the quantum solution state through measurements and classical postprocessing. Depending on the application, these quantities may include displacement components, derived mechanical responses, or other observables. The present study focuses on the quantum solution procedure and its computational characteristics; the implementation and computational costs of solution extraction are not considered.

Although the present formulation combines PHASE with RAQC, the operator representation and quantum linear system solution are distinct components. Therefore, alternative quantum linear system algorithms may be employed when compatible matrix-access mechanisms are available. Such alternatives may require different block encodings or operator-access models, and the associated conversion and implementation costs must be considered separately.

\section{Decomposition of the Stiffness Matrix via PHASE}
\label{sec:phase}

The PHASE algorithm constructs a Pauli representation of finite element
operators by exploiting the geometric locality of element contributions and the hierarchical structure of the mesh. Rather than decomposing the assembled global stiffness matrix, PHASE performs local decompositions in reduced operator spaces and combines their contributions through structured lifting and aggregation operations. This section summarizes the main steps of the algorithm; further details and complexity analysis are provided in Ref.~\cite{Philo:2027a}.

\begin{figure}
    \centering
    \includegraphics[width=0.99\textwidth]{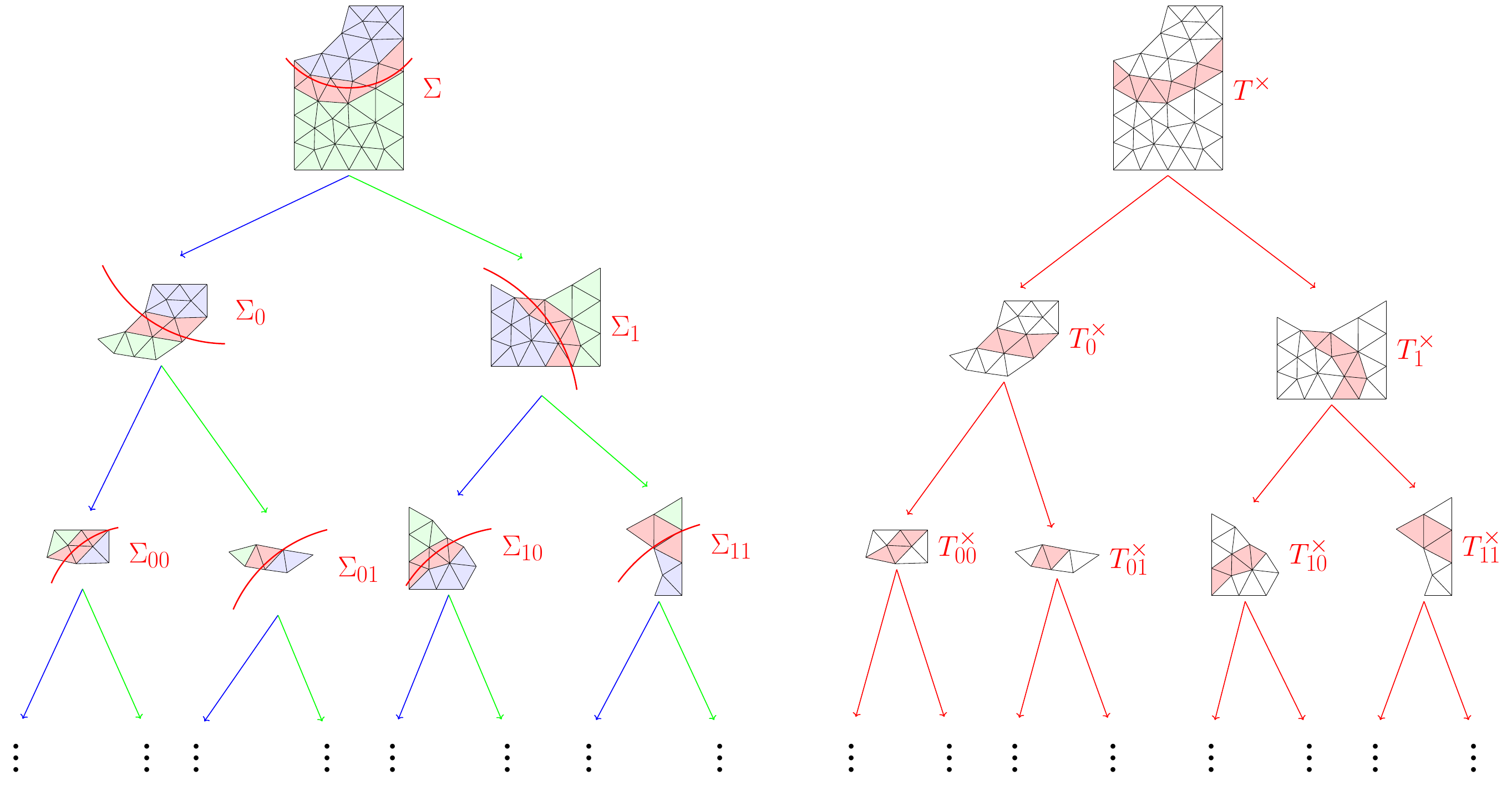}
    \caption{Example binary partition tree of a mesh{: recursive bisection of the mesh by separators $\Sigma_q$ (left), and the elements cut by each separator, $T^\times_q$ (right, shaded), which are assigned to the depth of the cut}.}
    \label{fig:phase-tree-ex}
\end{figure}

PHASE begins by recursively partitioning the computational domain approximated as a finite element mesh into subdomains, generating a binary partition tree (Fig.~\ref{fig:phase-tree-ex}). At each partition level, nodes are assigned a binary digit label that identifies the subdomain to which they belong. The resulting sequence of digits defines a \emph{coarse label} that encodes the node's location within the hierarchy. Local labels are subsequently assigned to the degrees of freedom within each subdomain, producing unique $n$-bit global labels. Here and through Section~\ref{sec:raqc-block-encoding}, $n$ denotes the length of these labels, i.e., the PHASE register size $n_P \geq \lceil \log_2 N \rceil$ introduced in Section~\ref{sec:quantum-solution-pipeline}; elsewhere, $n = \lceil \log_2 N \rceil$. This ordering tends to assign common binary prefixes to spatially neighboring degrees of freedom, thereby exposing the locality of finite element interactions in the operator representation.

The elements are also classified according to their position within the partition hierarchy. An element is considered cut when its nodes are separated into different subdomains by a partition. Its cut depth identifies the level at which this separation first occurs. Elements that remain within a leaf subdomain are assigned a cut depth corresponding to that leaf. For an element associated with a common binary prefix of length $k$, the first $k$ qubits encode its coarse spatial location, while the remaining $n-k$ qubits describe its local degrees of freedom. Consequently, the element contribution can be decomposed in a reduced operator space acting on $n-k$ qubits.

The reduced-space decomposition is performed using Tensorized Pauli Decomposition (TPD)
~\cite{hantzko2024tensorized}. Denoting the element contribution expressed in the reduced operator space by $K_e^{(k)}$, its Pauli expansion is
\begin{equation}
    K_e^{(k)}
    = \sum_{P\in{\mathcal{B}}_{n-k}}
    \beta_{e,P}P,
\end{equation}
where $\beta_{e,P}$ are the corresponding Pauli coefficients. Elements cut at deeper levels are thus decomposed in smaller spaces, at a cost of $\mathcal{O}((n-k)2^{n-k})$ per element instead of $\mathcal{O}(n2^n)$~\cite{Philo:2027a}.

The reduced operators are subsequently lifted into the
global $n$-qubit space by restoring the coarse binary
labels. For an element associated with the prefix
$b_1b_2\cdots b_k$, a reduced Pauli operator $P$ is
embedded as
\begin{equation}
    \widetilde{P}
    =
    \left(\bigotimes_{i=1}^{k}\Pi_{b_i}\right)
    \otimes P,
\end{equation}
where $\Pi_{b_i}=|b_i\rangle\langle b_i|$ is the projector associated with the corresponding coarse bit. Since $\Pi_b=(I+(-1)^b Z)/2$, the lifted operators can be expressed in the global Pauli basis.

Rather than explicitly expanding and accumulating all lifted operators, PHASE exploits the common prefixes shared by element contributions. Coefficients associated with the same hierarchical regions are combined using structured aggregation based on the Walsh--Hadamard transform. This avoids the need to enumerate the full set of $4^n$ Pauli strings during assembly and preserves the computational advantages of the reduced-space decompositions.

The resulting Pauli representation is algebraically equivalent to conventional finite element assembly, up to round-off, and provides the LCU coefficients and Pauli strings of the block encoding in Section~\ref{sec:raqc-block-encoding}.

\section{Solution of the Linear System using RAQC} \label{sec:raqc-evaluation}

\subsection{RAQC Overview}
\label{sec:raqc-workflow}

RAQC prepares an approximation of the solution state $|u\rangle$ of Eq.~\eqref{eq:target-state} by randomized eigenpath traversal; the formulation and notation follow Ref.~\cite{jennings2023efficient}. RAQC requires a Hermitian, invertible operator with spectral norm at most one. For the symmetric positive definite stiffness matrix, a scalar normalization suffices,
\begin{equation}
    \widehat K = \frac{K}{\Lambda_K},
    \qquad \Lambda_K \geq \|K\|_2 = \lambda_{\max}(K),
    \label{eq:raqc-normalized-K}
\end{equation}
which leaves the normalized solution state unchanged. Since $\lambda_{\max}(K)$ is expensive to compute for large systems, $\Lambda_K$ is in practice a computable upper bound, for example a Gershgorin bound from the row sums or from the element stiffness matrices~\cite{Fried:1973a,Fried:2020a}. The parameter that enters the RAQC bounds is $\kappa_{\mathrm{RAQC}}=\|\widehat K^{-1}\|_2=\Lambda_K/\lambda_{\min}(K)$, which exceeds the condition number $\kappa_K=\lambda_{\max}(K)/\lambda_{\min}(K)$ when $\Lambda_K>\lambda_{\max}(K)$. The effect of $\Lambda_K$ on the cost is discussed at the end of this subsection.

RAQC obtains the solution state through a parameterized Hamiltonian whose zero-eigenvalue eigenstate connects the initial state to the solution state. The interpolating operator is defined as
\begin{equation}
    A(s)=(1-s)Z\otimes I+sX\otimes\widehat K,
    \qquad s\in[0,1],
    \label{eq:raqc-interpolation}
\end{equation}
where $X$ and $Z$ are Pauli operators acting on an auxiliary qubit. Introducing $|\bar f\rangle=|+\rangle\otimes|f\rangle$ and the projector $P_{\bar f}^{\perp}=I-|\bar f\rangle\langle\bar f|$, the RAQC Hamiltonian is
\begin{equation}
    H(s)=
    \sigma^+\otimes A(s)P_{\bar f}^{\perp}
    +\sigma^-\otimes P_{\bar f}^{\perp}A(s),
    \label{eq:raqc-hamiltonian}
\end{equation}
where $\sigma^\pm=(X\pm iY)/2$ are the raising and lowering operators acting on an additional auxiliary qubit.

The Hamiltonian has a zero-eigenvalue eigenstate along the interpolation path, given by
\begin{equation}
    |y(s)\rangle =
    \frac{|0\rangle\otimes A(s)^{-1}|\bar f\rangle}
    {\|A(s)^{-1}|\bar f\rangle\|_2},
    \label{eq:raqc-eigenpath}
\end{equation}
which satisfies $H(s)|y(s)\rangle=0$. At the endpoints, the corresponding states are
\begin{equation}
    |y(0)\rangle=|0,-,f\rangle,
    \qquad
    |y(1)\rangle=|0,+,u\rangle.
    \label{eq:raqc-endpoints}
\end{equation}
The null space of $H(s)$ is two-dimensional: it also contains $|1\rangle\otimes|\bar f\rangle$. Evolution under $H(s)$ does not couple this state to $|y(s)\rangle$, so it plays no role in the traversal~\cite{subasi2019adiabatic}. The zero eigenvalue is separated from the rest of the spectrum of $H(s)$ by a gap bounded below by
\begin{equation}
    \Delta(s)=\sqrt{(1-s)^2+(s/\kappa_{\mathrm{RAQC}})^2},
    \label{eq:raqc-gap}
\end{equation}
which equals $1$ at $s=0$ and approximately $1/\kappa_{\mathrm{RAQC}}$ near $s=1$; its minimum, $1/\sqrt{1+\kappa_{\mathrm{RAQC}}^2}$, lies at $s=\kappa_{\mathrm{RAQC}}^2/(1+\kappa_{\mathrm{RAQC}}^2)$. Through this gap, $\kappa_{\mathrm{RAQC}}$ determines the interpolation schedule, the evolution times and the cost.

Rather than evolving continuously, RAQC advances along the eigenpath through $q$ randomized Hamiltonian simulation steps~\cite{subasi2019adiabatic},
\begin{equation}
    |\psi_{j+1}\rangle =
    e^{-iH(s_j)t_j}|\psi_j\rangle,
    \label{eq:raqc-evolution}
\end{equation}
where $t_j$ is a random evolution time. The interpolation points are $s_j=s(v_j)$ with $v_j$ uniformly spaced in $[v_a,v_b]$; the functions $s(v)$, $v_a$ and $v_b$, given in Ref.~\cite{jennings2023efficient}, depend only on $\kappa_{\mathrm{RAQC}}$ and place the $s_j$ more densely near $s=1$, where the gap is smallest. The times $t_j$ are drawn from a distribution with $\langle|t_j|\rangle=2.32132/\Delta(s_j)$ and $\mathrm{Var}(|t_j|)=9.36238/\Delta(s_j)^2$. Its characteristic function vanishes outside $[-\Delta(s_j),\Delta(s_j)]$, so averaging over $t_j$ removes the coherences between the null space of $H(s_j)$ and its complement exactly~\cite{boixo2009}; the remaining error is due to the finite number of steps. With $q$ steps, the fidelity of the ideal traversal with $|y(1)\rangle$ is at least $\big(1-(v_b-v_a)^2/q^2\big)^q$, where $v_b-v_a\le\sqrt{2}\log(2\kappa_{\mathrm{RAQC}}+3)$, and the prescribed step count
\begin{equation}
    q=\Big\lceil\big(1.064+0.16\,\kappa_{\mathrm{RAQC}}^{-1/3}\big)(v_b-v_a)^2\Big\rceil=\mathcal{O}\big(\log^2\kappa_{\mathrm{RAQC}}\big),
    \label{eq:raqc-steps}
\end{equation}
guarantees at least $0.39$ for $\kappa_{\mathrm{RAQC}}\ge2$; a larger $q$ raises this bound.

In the complete algorithm, the traversal is followed by eigenstate filtering, a quantum-signal-processing approximation of the projector onto the null space of $H(1)$. When filtering succeeds, the output state is within $\epsilon$ of the solution state in the trace norm $\|\cdot\|_1$; otherwise the protocol is repeated, and the overall success probability is at least $0.39-0.201\epsilon$. The accuracy $\epsilon$ enters the cost through this step and through the accuracy of each Hamiltonian simulation step. The emulations in this work omit the filtering step, so the reported accuracy is that of the finite-step traversal and carries no $\epsilon$ guarantee. 

Each evolution step accesses $\widehat K$ through the block encoding $U_K$ constructed from the PHASE representation (Section~\ref{sec:raqc-block-encoding}). Since $U_K$ encodes $K/\alpha$ with $\alpha=\sum_k|\alpha_k|$, it encodes $\widehat K$ with normalization
\begin{equation}
    \widehat\alpha=\frac{\alpha}{\Lambda_K}=\frac{1}{\Lambda_K}\sum_{k=1}^{M}|\alpha_k|.
    \label{eq:raqc-alpha}
\end{equation}
The block encoding of $H(s)$ built from $U_K$ has normalization $\alpha_s=(1-s)+\widehat\alpha s$, and each evolution $e^{-iH(s)t}$ takes a number of calls that grows linearly with $\alpha_s|t|$ (Section~\ref{sec:ham-sim}).

Combining the aforementioned costs, the expected number of calls to $U_K$ scales as $\mathcal{O}(\widehat\alpha\,\kappa_{\mathrm{RAQC}}\log(\kappa_{\mathrm{RAQC}}/\epsilon))$. Because $\widehat\alpha$ is inversely proportional to $\Lambda_K$ and $\kappa_{\mathrm{RAQC}}$ is proportional to it, the product that governs the leading-order cost,
\begin{equation}
    \widehat\alpha\,\kappa_{\mathrm{RAQC}}=\frac{\sum_{k}|\alpha_k|}{\lambda_{\min}(K)}\;\geq\;\kappa_K,
    \label{eq:raqc-figure-of-merit}
\end{equation}
does not depend on $\Lambda_K$; the inequality follows from $\|K\|_2\le\sum_k|\alpha_k|$. A conservative choice of $\Lambda_K$ therefore increases the bound on the cost only through logarithmic factors. The property of the finite element operator that determines the query cost is $\sum_k|\alpha_k|/\lambda_{\min}(K)$ rather than the condition number alone. The schedule, the evolution times and the step count also require $\lambda_{\min}(K)$ and a computable lower bound on $\lambda_{\min}(K)$ is necessary. A lower bound that is smaller than $\lambda_{\min}(K)$ by a factor $r$ multiplies $\widehat\alpha\,\kappa_{\mathrm{RAQC}}$ through Eq.~(\ref{eq:raqc-figure-of-merit}) and increases the calls to $U_K$. The gate cost of each call is derived in Section~\ref{sec:raqc-block-encoding}.

\subsection{Block encoding of $H(s)$ from the PHASE representation}
\label{sec:raqc-block-encoding}

The block encoding of $H(s)$ accessed by the Hamiltonian simulation is assembled from the PHASE output $\{\alpha_k,P_k\}_{k=1}^{M}$ and the load vector. The PHASE representation enters through the linear combination of unitaries (LCU)~\cite{childs2012hamiltonian} of the stiffness operator. With $a=\lceil\log_2M\rceil$ ancilla qubits, the prepare unitary $\mathrm{PREP}\,|0^a\rangle=\sum_k\sqrt{|\alpha_k|/\alpha}\,|k\rangle$ and the select unitary $\mathrm{SEL}=\sum_k|k\rangle\langle k|\otimes\mathrm{sgn}(\alpha_k)P_k$ give
\begin{equation}
    U_K=(\mathrm{PREP}^\dagger\otimes I)\,\mathrm{SEL}\,(\mathrm{PREP}\otimes I),
    \qquad
    (\langle0^a|\otimes I)\,U_K\,(|0^a\rangle\otimes I)=\frac{K}{\alpha}=\frac{\widehat K}{\widehat\alpha},
    \label{eq:be-UK}
\end{equation}
which is a block encoding of $\widehat K$ with the normalization $\widehat\alpha$. The magnitudes $|\alpha_k|$ set the amplitudes of the prepare operator, and the signs and Pauli strings define the select operator. The remaining steps do not depend on the PHASE structure and follow Ref.~\cite{jennings2023efficient}. $U_K$ and a single-qubit rotation that depends on $s$ form a block encoding of $A(s)$ with normalization $\alpha_s=1-s+\widehat\alpha s$. The projector $P_{\bar f}^{\perp}$ is block encoded as the average of the identity and a reflection about $|\bar f\rangle$, which is implemented with the load-state unitary $U_f|0^n\rangle=|f\rangle$, its inverse, and a reflection about $|0^{n+1}\rangle$. The products $A(s)P_{\bar f}^{\perp}$ and $P_{\bar f}^{\perp}A(s)$ are then combined into the block encoding $U_{H(s)}$ with normalization $\alpha_s$. The prepare operator is implemented by coherent alias sampling, which uses, in addition to the $a$ index qubits, registers for the alternate indices ($a$ qubits), the keep values and a uniform comparison value ($\mu$ qubits each), and one comparison qubit~\cite{babbush2018encoding}. These registers remain entangled with the index register until the inverse prepare operator is applied, hence $U_K$ requires $2a+2\mu+1$ ancilla qubits. The operator $H(s)$ itself acts on $n+2$ qubits: the $n$ system qubits ($n=n_P$, Section~\ref{sec:phase}), the qubit that doubles $\hat K$ in $A(s)$, and the qubit that carries $\sigma^{\pm}$ in $H(s)$. Its block encoding $U_{H(s)}$ requires two additional ancillas beyond those of $U_K$ for a total of $2a+2\mu+3$ ancillas. The QSP evolution adds one signal qubit and one qubit that combines the even and odd polynomials. The algorithm therefore uses a total of $n+2a+2\mu+7$ logical qubits. Each call to $U_{H(s)}$ contains one controlled call to $U_K$, two calls each to $U_f$ and $U_f^\dagger$, and two controlled reflections about $|0^{n+1}\rangle$. Since only the single-qubit rotation depends on $s$, the prepare and select unitaries are compiled once for the entire traversal.

The gate cost of one call to $U_{H(s)}$, including the QSP operations between consecutive calls, is dominated by the LCU over the $M$ Pauli terms. The select operator is implemented by unary iteration with $4(M-1)$ T gates, whereas the prepare operator and its inverse are implemented using coherent alias sampling with $4(M+\mu)+\mathcal{O}(\log M)$ T gates each, where $\mu$ is the number of bits of the amplitudes~\cite{babbush2018encoding}. The multi-controlled operations, namely the two controlled reflections and the conjunction of the ancillas  required by QSP, are built from logical-AND gates with four T gates each~\cite{babbush2018encoding}. The T-count per call is then given as
\begin{equation}
    T_{\mathrm{call}}=(4M-4)+8(M+\mu)+8(n+1)+{4(2a+2\mu+2)}+4\,T_f
    +4\,T_{\mathrm{rot}}(\epsilon_r)+\mathcal{O}(\log M),
    \label{eq:be-Tcall}
\end{equation}
where $T_f$ is the T-count for the load-state unitary, $U_f$, and $T_{\mathrm{rot}}(\epsilon_r)\approx3\log_2(1/\epsilon_r)$, to leading order, is the T-count of a single-qubit rotation synthesized to accuracy $\epsilon_r$~\cite{ross2016optimal}. Four rotations are needed per call: the $s$-dependent rotation, its inverse, and the two multiplexed QSP phase rotations. To leading order, $T_{\mathrm{call}}\approx12M+8n+4T_f$, and the T-count of a run is $Q\,T_{\mathrm{call}}$, where $Q$ is the expected number of calls to $U_K$. The cost $T_f$ naturally depends on the structure of the load vector: a load vector with $d$ nonzero entries can be prepared with $\mathcal{O}(dn)$ gates~\cite{Ramacciotti:2024a,Li:2025a}, whereas a dense load vector requires $\mathcal{O}(2^n)$ rotations~\cite{mottonen2004transformation}. The circuits also use temporary ancillas that are returned to $|0\rangle$ within the operation that uses them and are not included in the qubit count. Since no circuit optimizations are included, Eq.~\eqref{eq:be-Tcall} is an upper estimate for this construction. The T-count per call thus grows linearly with $M$, whereas the number of qubits grows with $\log_2M$.

 \subsection{Hamiltonian Simulation Methods}
 \label{sec:ham-sim}

The randomized eigenpath traversal in RAQC requires repeated implementation of the Hamiltonian evolution operator $U(s,t)=e^{-iH(s)t}$ for different interpolation parameters $s$ and randomly sampled evolution times $t$. The computational cost and accuracy of this operation depend on the selected Hamiltonian simulation method. In this work, two gate-based methods are considered, quantum signal processing (QSP) and the Lie--Trotter product formula, which approximate the evolution with quantum circuits. In addition, two classical evaluations of the exact exponential are used in the emulations: a dense matrix exponential with Qiskit's \texttt{HamiltonianGate} and a block-structured evaluation based on a singular value decomposition. These evaluations do not represent fault-tolerant quantum circuits.

 \subsubsection{Quantum Signal Processing}

QSP implements polynomial transformations of block-encoded operators~\cite{low2016,gilyen2019,chakraborty2018}; here it acts on the block encoding of $H(s)/\alpha_s$ (Section~\ref{sec:raqc-block-encoding}). Its query count, linear in $\alpha_s t$ with an additive $\log(1/\delta)$ term for accuracy $\delta$, matches the known lower bounds~\cite{low2016,low2019qubitization}; other methods with block-encoded access, such as the truncated Taylor series~\cite{berry2015truncated} and QSVT~\cite{gilyen2019}, offer no asymptotic advantage over it.

The evolution operator is obtained from the Jacobi--Anger expansion~\cite{low2016}, which approximates $\cos(\tau x)$ and $\sin(\tau x)$ on $x\in[-1,1]$ by even and odd polynomials of degree at most
\begin{equation}
    d=\left\lceil \frac{e}{2}|\tau|+\log\frac{c}{\delta}\right\rceil,
    \qquad \tau=\alpha_s t,
    \qquad c\approx 1.478,
    \label{eq:qsp-degree}
\end{equation}
applied to $H(s)/\alpha_s$, these polynomials approximate $\cos(H(s)t)$ and $\sin(H(s)t)$, and $e^{-iH(s)t}=\cos(H(s)t)-i\sin(H(s)t)$. Each polynomial is implemented by a QSP circuit that makes $d$ calls to the block encoding of $H(s)$. Rather than constructing the two circuits separately and combining them by LCU, the phase angles of the two circuits are multiplexed so that both polynomials share the same $d$ calls. The resulting circuit encodes approximately $e^{-iH(s)t}/2$, and robust oblivious amplitude amplification, which applies this circuit three times, restores an approximately unitary evolution operator. The evolution therefore requires $3\lceil e\alpha_s|t|/2+\log(2c/\delta)\rceil$ calls to the block encoding of $H(s)$.

The QSP phase angles are computed classically for each polynomial~\cite{gilyen2019,dong2021}. Since $\tau=\alpha_{s_j}t_j$ changes from step to step, this precomputation is repeated at every step of the traversal, which is a practical overhead of the QSP approach.

\subsubsection{Lie--Trotter}
\label{sec:trotter}

The Lie--Trotter formula, the most widely used product formula, needs no ancilla qubits but requires an explicit Pauli expansion of $H(s)$, and its cost grows superlinearly in $t$, as does that of randomized compilers such as qDRIFT~\cite{lloyd1996,childs2021trotter,campbell2019qdrift}.

The Hamiltonian $H(s)$ of Eq.~\eqref{eq:raqc-hamiltonian} acts on $n+2$ qubits and can be expanded in the Pauli basis as
\begin{equation}
    H(s)=\sum_{j=1}^{L}H_j(s),
    \qquad H_j(s)=c_j(s)\,Q_j,
    \qquad Q_j\in\{I,X,Y,Z\}^{\otimes(n+2)},
    \label{eq:trotter-pauli}
\end{equation}
with real coefficients $c_j(s)$, since $H(s)$ is Hermitian. Each term is a scaled Pauli string and $e^{-iH_j(s)\tau}=e^{-ic_j(s)\tau Q_j}$ is a single Pauli rotation, which is implemented by one single-qubit $z$-rotation and $\mathcal{O}(n)$ Clifford gates, up to the synthesis error of the rotation.
The {Lie--Trotter} product formula approximates the matrix exponential as 
\begin{equation}
    e^{-iH(s)t} \approx \left(\prod_j e^{-iH_j(s)t/r} \right)^r,
    \label{eq:lie-trotter}
\end{equation}
where $r$ denotes the number of Trotter steps. As $r \to \infty$, the approximation converges to the exact exponential, while for finite $r$, the error depends on the commutators between the Hamiltonian components~\cite{lloyd1996,childs2021trotter}. For the first-order formula~\cite{childs2021trotter},
\begin{equation}
    \left\|e^{-iH(s)t}-\Big(\prod_{j}e^{-iH_j(s)t/r}\Big)^{r}\right\|_2
    \le\frac{t^2}{2r}\sum_{j<k}\big\|[H_j(s),H_k(s)]\big\|_2
    \label{eq:trotter-error}
\end{equation}
an accuracy of $\delta$ requires $r=\mathcal{O}(t^2/\delta)$ steps, each containing $L$ Pauli rotations. The cost therefore grows quadratically with the evolution time, whereas the QSP cost in Eq.~\eqref{eq:qsp-degree} grows linearly. Since $\langle|t_j|\rangle\propto1/\Delta(s_j)$ reaches $\mathcal{O}(\kappa_{\mathrm{RAQC}})$ near $s=1$, this difference increases cost more near the end of the traversal.

Unlike QSP, this approach does not use the block encoding $U_K$; it requires the Pauli expansion of $H(s)$ itself. This expansion is not supplied by PHASE: besides the terms generated by $\widehat K$, $H(s)$ contains products of $A(s)$ with the projector $|\bar f\rangle\langle\bar f|$. The Pauli coefficients of this projector, $\langle\bar f|Q|\bar f\rangle/2^{n+1}$, are in general nonzero for a number of strings that grows exponentially with $n$ unless $f$ has exploitable structure. The number of terms $L$, and with it the gate cost of each Trotter step, therefore depends strongly on the load vector.

\subsubsection{Classical Emulation}
\label{sec:classical-emulation}

The first evaluation uses Qiskit's \texttt{HamiltonianGate}, which computes the exponential of the dense matrix $H(s)$ with \texttt{scipy.linalg.expm} and applies it as a single unitary gate in the statevector simulator~\cite{javadiabhari2024,qiskit_hamiltonian_gate}.

The second evaluation uses the block structure of $H(s)$. Writing a state as $|0\rangle\otimes a+|1\rangle\otimes b$, with the first factor referring to the auxiliary qubit on which $\sigma^\pm$ act, Eq.~\eqref{eq:raqc-hamiltonian} gives $H(s)=\begin{pmatrix}0&B\\B^\top&0\end{pmatrix}$ with the real $2N\times2N$ matrix $B=A(s)P_{\bar f}^{\perp}$. With the singular value decomposition $B=U\Sigma W^\top$,
\begin{equation}
    e^{-iH(s)t}\begin{pmatrix}a\\b\end{pmatrix}
    =\begin{pmatrix}U\cos(\Sigma t)U^\top a-iU\sin(\Sigma t)W^\top b\\ W\cos(\Sigma t)W^\top b-iW\sin(\Sigma t)U^\top a\end{pmatrix}
    \label{eq:svd-evolution}
\end{equation}
for every $t$. Since the decomposition does not depend on $t$, one decomposition per step serves all trajectories, which are propagated together: each step costs one singular value decomposition, $\mathcal{O}(N^3)$ operations, shared by all trajectories, and $\mathcal{O}(N^2)$ operations per trajectory.

Both evaluations operate on dense matrices, $H(s)$ of dimension $2^{n+2}$ or $B$ of half that dimension, at a classical cost that grows as $\mathcal{O}(N^3)$ per evolution step. They are therefore not quantum algorithms for Hamiltonian simulation but classical emulations of exact evolution. Their role in this work is to apply the update in Eq.~\eqref{eq:raqc-evolution} without simulation error, so that the error of the randomized traversal can be assessed separately from the error of a particular Hamiltonian simulation method.

\section{Numerical Studies and Resource Estimates}
\label{sec:performance-analysis}

In this section, we address how compactly and accurately PHASE represents the stiffness matrix (Section~\ref{sec:phase-ubracket}); what it costs to emulate the Hamiltonian simulation methods (Section~\ref{sec:ham-sim-results}); how accurately the randomized eigenpath traversal prepares the solution state (Section~\ref{sec:ubracket-accuracy}); and the resources required for fault-tolerant execution (Section~\ref{sec:resources}). The first and the last are analyses of the operator and of the cost model, whereas the other two rely on classical emulation of the quantum algorithm. 

\subsection{Numerical setup}
\label{sec:num-setup}

\subsubsection{Test problems}
\label{sec:test-problems}

\begin{figure} 
\centering
\includegraphics[width=0.99\textwidth]{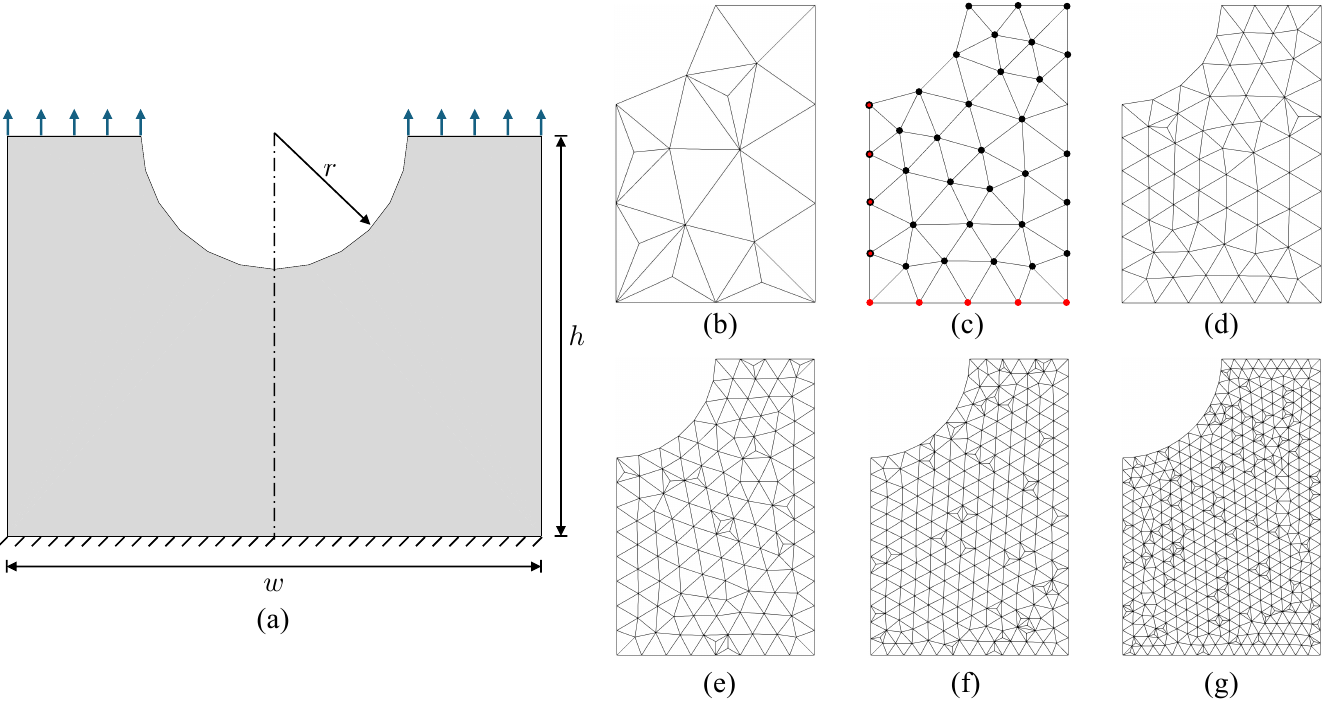}
\caption{U-bracket problem: (a)~Geometry, boundary and loading conditions configuration; (b)--(g)~meshes used in the simulations.}
\label{UBracket_Definition}
\end{figure}

The RAQC-FEM pipeline is applied to the deformation of a linear elastic U-bracket, whose geometry, boundary conditions and loading are shown in Fig.~\ref{UBracket_Definition}(a). The geometry is defined by $w=200$~cm, $h=150$~cm, $r=50$~cm, and unit thickness. The material is isotropic, with Young's modulus $10$~MPa and Poisson's ratio $0.3$, and plane-stress conditions are assumed. The bracket is fixed at the bottom. A total tensile vertical force of $10^5$~N is applied to the top edge of the modeled half (length $50$~cm), distributed as equal forces at the nodes of that edge.

Because the load enters RAQC only through the normalized state $|f\rangle$, its magnitude sets the scale of the physical displacements but does not affect the simulation results. Only half of the bracket is discretized, exploiting symmetry, with a roller condition (zero normal displacement) on the symmetry plane; all essential boundary conditions are therefore homogeneous. Six meshes of increasing resolution are used (Figs.~\ref{UBracket_Definition}(b)--(g) and Table~\ref{UBracket_Mesh_Data}) with linear triangular elements. The meshes are constructed such that the number of free degrees of freedom is exactly $N=2^n$, $n=5,\dots,10$, and the reduced system needs no padding to a power of two. The Hamiltonian $H(s)$ therefore acts on $n+2$ qubits.

\begin{table}[h]
\centering
\begin{tabular}{|c||c|c|c|c|c|c|}
\hline
Mesh \# & 1 & 2 & 3 & 4 & 5 & 6 \\
\hline
Nodes & 20 & 39 & 74 & 141 & 275 & 537 \\
\hline
Elements & 28 & 57 & 118 & 241 & 492 & 995 \\
\hline
Free DOF & 32 & 64 & 128 & 256 & 512 & 1024 \\
\hline
$n$ & 5 & 6 & 7 & 8 & 9 & 10 \\
\hline
\end{tabular}
\caption{Discretization information for the U-bracket example.}
\label{UBracket_Mesh_Data}
\end{table}

The emulation cost of the Hamiltonian simulation methods is examined in Section~\ref{sec:ham-sim-results} on a one-dimensional steady-state heat equation with homogeneous Dirichlet boundary conditions,
\begin{equation} \label{strongFormHeatEqn}
    \frac{d^2 u (x)}{d x^2} + b(x) = 0, \quad x \in [0,1]; \quad u(0) = u(1) = 0
\end{equation}
with a uniform source, $b(x)=1$. Linear elements on a uniform grid with $2^n$ interior nodes give a tridiagonal stiffness matrix with $N=2^n$ degrees of freedom.

\subsubsection{Error measures}
\label{sec:emulation}

The results of Section~\ref{sec:ubracket-accuracy} are obtained by classical statevector emulation of the randomized eigenpath traversal on the $n+2$ qubits on which $H(s)$ acts, with the two independent implementations of Section~\ref{sec:classical-emulation}. The initial state $|y(0)\rangle=|0,-,f\rangle$ is prepared exactly, and each step applies the evolution operator of Eq.~\eqref{eq:raqc-evolution} exactly, so that the measured error is that of the finite-step traversal. For identical random seeds, the two implementations produce states that agree to within round-off error at every step (Table~\ref{tab:raqc-steps}).

The emulation forms $H(s_j)$ directly from $\widehat K$ and $|f\rangle$, without $U_K$ or the PHASE representation. Since $H(s)$ depends on $K$ only as an operator and PHASE reproduces $K$ to machine precision (Section~\ref{sec:phase-ubracket}), the dynamics are unchanged, and $\widehat\alpha$ enters only the cost estimates (Section~\ref{sec:resources}).

Table~\ref{tab:raqc-steps} lists the parameters and fidelity bounds for the six meshes. $\Lambda_K$ is set to the exact $\lambda_{\max}(K)$, so that $\kappa_{\mathrm{RAQC}}=\kappa_K$. Two studies are performed: a size study, with all six meshes at $q=500$ steps, which is 2.6 to 6.8 times the step count of Eq.~\eqref{eq:raqc-steps}, and a step-count study at $n=7$ with $q=50$, $100$, $250$, $500$, $1000$ and $2000$.

\begin{table}[h]
\centering
\caption{RAQC parameters, fidelity bounds and verification of the U-bracket emulations at $q=500$. Mean $F$: over $10^4$ SVD-based trajectories (standard error $\le1.3\times10^{-4}$); $\max\|\Delta\psi\|_2$: largest difference between the Qiskit and SVD-based states over all steps for identical seeds.}
\label{tab:raqc-steps}
\small\setlength{\tabcolsep}{3.5pt}
\begin{tabular}{|c||c|c|c|c|c|c|}
\hline
$n$ & 5 & 6 & 7 & 8 & 9 & 10 \\
\hline
$\kappa_{\mathrm{RAQC}}=\kappa_K$ & 157.5 & 303.6 & 656.2 & 1450.5 & 3510.8 & 5884.4 \\
\hline
$v_b-v_a$ & 8.14 & 9.07 & 10.16 & 11.28 & 12.53 & 13.26 \\
\hline
Prescribed $q$ & 73 & 90 & 112 & 138 & 169 & 189 \\
\hline
Closed-form bound & 0.876 & 0.848 & 0.814 & 0.775 & 0.731 & 0.704 \\
\hline
Overlap-product bound & 0.9829 & 0.9774 & 0.9741 & 0.9666 & 0.9623 & 0.9584 \\
\hline
Mean $F$ & 0.9829 & 0.9775 & 0.9742 & 0.9667 & 0.9623 & 0.9585 \\
\hline
Qiskit trajectories & 5 & 5 & 5 & 5 & 5 & 2 \\
\hline
$\max\|\Delta\psi\|_2$ & $8\times10^{-13}$ & $2\times10^{-12}$ & $3\times10^{-12}$ & $8\times10^{-12}$ & $1.4\times10^{-11}$ & $1.2\times10^{-11}$ \\
\hline
\end{tabular}
\end{table}

At each step, $t_j=x_j/\Delta(s_j)$, with $x_j$ drawn by exact rejection sampling from the density proportional to $\big(J_{1.165}(|x|/2)/|x|^{1.165}\big)^2$~\cite{jennings2023efficient}. Over four million samples, the mean of $|x|$ is $2.3219\pm0.0014$ (exact value 2.32132), and the empirical characteristic function vanishes outside $[-1,1]$ to within Monte Carlo noise ($\le1.1\times10^{-3}$). The numerically computed gap of $H(s_j)$ equals $\Delta(s_j)$ at every interpolation point, and the null space is two-dimensional, so each step realizes exact dephasing.

Each trajectory propagates a single pure state with one sample $\{t_j\}$ of the evolution times, and the channel of Section~\ref{sec:raqc-workflow} is the average over trajectories. Since the fidelity is linear in the density matrix, the fidelity of the channel output equals the mean trajectory fidelity, to which the bounds in Table~\ref{tab:raqc-steps} apply. The SVD-based implementation computes $10^4$ trajectories for each mesh and step count; the Qiskit implementation five seeded trajectories per mesh, and two at $n=10$.

We denote $|\bar y\rangle=|y(1)\rangle=|0,+,u\rangle$ as the ideal final state, where $|u\rangle$ is the normalized classical finite element solution, and $|\psi_q\rangle$ as the emulated state after $q$ steps, with its complex amplitudes. Three error measures are considered. The fidelity is expressed as
\begin{equation}
    F=|\langle\bar y|\psi_q\rangle|^2
    \label{eq:fidelity}
\end{equation}
The state error is the distance from $|\bar y\rangle$ after removal of the global phase,
\begin{equation}
    e_s=\min_{\theta}\big\||\psi_q\rangle-e^{i\theta}|\bar y\rangle\big\|_2=\sqrt{2\big(1-\sqrt{F}\big)},
    \label{eq:state-error}
\end{equation}
where the minimum is attained at $\theta^*=\arg\langle\bar y|\psi_q\rangle$. The displacement error compares the component of $|\psi_q\rangle$ in the $|0,+\rangle$ sector of the auxiliary qubits with $|u\rangle$,
\begin{equation}
    e_u=\big\|\tilde u-|u\rangle\big\|_2,
    \qquad
    \tilde u=e^{-i\theta^*}\big(\langle 0,+|\otimes I\big)|\psi_q\rangle.
    \label{eq:disp-error}
\end{equation}
Since $|u\rangle$ has unit norm, $e_u$ is the relative error of the displacements $\|K^{-1}f\|_2\,\tilde u$, obtained by scaling $\tilde u$ with the norm of the classical solution. Because $\langle 0,+|\otimes I$ has unit norm and maps $|\bar y\rangle$ to $|u\rangle$, $e_u\le e_s$. Since $H(s)$ and $|y(0)\rangle$ are real, Eq.~\eqref{eq:svd-evolution} keeps the amplitudes in the $|0\rangle$ sector of the first auxiliary qubit real and those in the $|1\rangle$ sector imaginary at every step, resulting in real valued $\tilde u$. All three measures are computed from the full state vector.

\begin{figure} 
\centering
\includegraphics[width=0.6\textwidth]{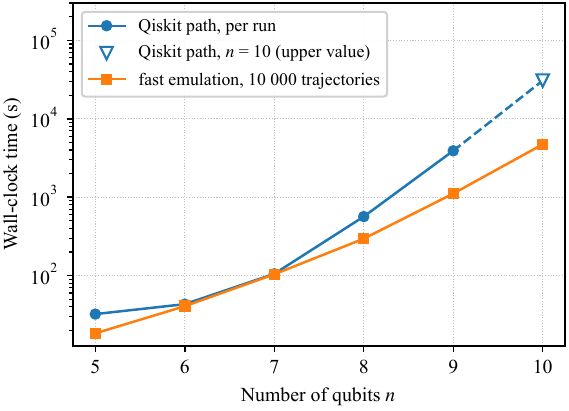}
\caption{Wall-clock time of the classical emulation of RAQC-FEM ($q=500$): one Qiskit trajectory and $10^4$ SVD-based trajectories. The Qiskit value at $n=10$ is an upper bound.}
\label{UBracket_Performance}
\end{figure}

The cost of both implementations grows as $\mathcal{O}(N^3)$ per step (Section~\ref{sec:classical-emulation}), i.e., exponentially in the number of qubits. Figure~\ref{UBracket_Performance} shows the wall-clock time on one laptop (Apple M1 Max, 64~GB). One Qiskit trajectory took 32~s at $n=5$, 65~min at $n=9$, and up to 8.5~h with 22~GB of memory at $n=10$; $10^4$ SVD-based trajectories took 18~s at $n=5$ and 79~min at $n=10$.

\subsection{PHASE representation of the U-bracket stiffness matrices}
\label{sec:phase-ubracket}

PHASE was applied to the six meshes of the U-bracket geometry with the element stiffness matrices and boundary conditions described above. The PHASE representation reproduces the global stiffness matrix to machine precision.
All coefficients are real, and no Pauli string with an odd number of $Y$ factors appears, as expected for a real symmetric matrix.

The two coarsest meshes ($n=5,6$) contain fewer elements than the partitioning threshold set for the PHASE implementation (100 elements) and are not partitioned; PHASE then uses the initial ordering of the degrees of freedom on $n$ qubits. For $n\ge7$, the mesh is partitioned, and each leaf subdomain is padded to the size of the largest leaf, so that the leaf address occupies the leading qubits. The representation then acts on $n_P>n$ qubits ($n_P=8,9,10,12$ for $n=7$--$10$ as summarized in Table~\ref{tab:phase-ubracket}), and $K$ occupies $N$ of the $2^{n_P}$ indices. The padded indices are filled with a multiple of the identity, which gives the operator
\begin{equation}
    K_P=\Pi\big(K\oplus c_P\,I_{2^{n_P}-N}\big)\Pi^\top,
    \qquad
    f_P=\Pi\big(f\oplus0\big),
    \qquad
    K_P^{-1}f_P=\Pi\big(K^{-1}f\oplus0\big),
    \label{eq:phase-padding}
\end{equation}
where $\Pi$ is the permutation to the PHASE ordering and $c_P=\lambda_{\min}(K)$. For $c_P\in[\lambda_{\min}(K),\allowbreak\lambda_{\max}(K)]$, $K_P$ has the same extreme eigenvalues as $K$. By the choice of the constant factor, $\Lambda_K$, $\kappa_{\mathrm{RAQC}}$ and the gap $\Delta(s)$ for $K_P$ remain identical to $K$. Since $f_P$ vanishes on the padded indices and $A(s)$ is block diagonal with respect to them, the traversal never leaves the unpadded subspace, and the solution state is unchanged. The padding requires $n_P-n$ more qubits and additional Pauli terms, which contribute less than 0.02\% of $\sum_k|\alpha_k|$ for cases studied in this work. We note that the choice $c_P=\lambda_{\min}(K)$ requires $\lambda_{\min}(K)$, which is not available without an eigenvalue computation. With the computable choices $c_P=\lambda_{\max}(K)$ or $c_P=\Lambda_{\mathrm G}$ (see below), $\sum_k|\alpha_k|$ increases by 2.4--4.0\% or 8--11\%, and $Q$ by factors of 1.02--1.04 or 1.08--1.11, for $n=7$--$10$.

\begin{table}[h]
\centering
\caption{PHASE representation of the U-bracket stiffness matrices. Reported ranges are over 20 random partitions.}
\label{tab:phase-ubracket}
\footnotesize\setlength{\tabcolsep}{3pt}
\begin{tabular}{|l||c|c|c|c|c|c|}
\hline
$n$ & 5 & 6 & 7 & 8 & 9 & 10 \\
\hline
$n_P$ & 5 & 6 & 8 & 9 & 10 & 12 \\
\hline
$M$ & 512 & 1904 & 20544 & 67104 & 127360 & 1385984 \\
Range & -- & -- & $1.1$--$2.2\cdot10^4$ & $4.1$--$14\cdot10^4$ & $1.2$--$4.0\cdot10^5$ & $3.9$--$16\cdot10^5$ \\
\hline
$M'$ & 528 & 2080 & 32896 & 131328 & 524800 & 8390656 \\
\hline
$D_x$ & 32 & 62 & 161 & 270 & 311 & 721 \\
\hline
$\sum_k|\alpha_k|/\lambda_{\max}$ & 4.63 & 9.28 & 17.3 & 29.1 & 32.8 & 71.8 \\
Range & -- & -- & 12.8--18.6 & 23.5--30.1 & 32.1--40.2 & 56--80 \\
\hline
$\Lambda_{\mathrm G}/\lambda_{\max}$ & 1.43 & 1.55 & 1.41 & 1.48 & 1.56 & 1.60 \\
\hline
$\Lambda_{\mathrm{el}}/\lambda_{\max}$ & 2.17 & 1.86 & 2.25 & 2.40 & 2.88 & 3.10 \\
\hline
\end{tabular}
\end{table}

Table~\ref{tab:phase-ubracket} provides the summary of the PHASE decomposition. Let $M$ and $M'=(4^{n_P}+2^{n_P})/2$ respectively denote the number of Pauli strings used by PHASE and all possible real symmetric Pauli strings on $n_P$ qubits. For unpartitioned meshes ($n=5$, $6$), $M$ is 92--97\% of $M'$, whereas for the partitioned meshes, the fraction is smaller (17--62\%). $M$ follows from the structure of the Pauli basis. Let us express a Pauli string, up to a phase, as $X^{x}Z^{z}$ with $x,z\in\{0,1\}^{n_P}$. The coefficients of all strings with a given $X$-part $x$ are, up to signs, the Walsh--Hadamard transform of the vector of matrix entries $(K_P)_{i\oplus x,i}$, $i=0,\dots,2^{n_P}-1$. Only $X$-parts $x=i\oplus j$ of nonzero entries $(K_P)_{ij}$ occur, and for a real symmetric matrix only strings with an even number of $Y$ factors contribute. Hence
\begin{equation}
    M \le 2^{n_P-1}(D_x+1),
    \label{eq:phase-term-bound}
\end{equation}
where $D_x$ is the number of distinct $X$-parts. $M$ lies at 80--99\% of this bound, because on an unstructured mesh the entries along each $X$-part vary from element to element and their Walsh--Hadamard transforms are nearly dense. Since $D_x$ grows approximately in proportion to $N$ ($D_x/N=0.6$--$1.3$), $M$ grows approximately as $N^2$. The Pauli representations of these matrices, with 9--14 nonzero entries per row, have about as many terms as a dense $N\times N$ matrix has entries. This is a property of the Pauli basis rather than of the mesh: the tridiagonal stiffness matrix of the heat problem has $M=N$ Pauli terms, whereas a decomposition into $2\log_2N+1$ unitaries that are not Pauli strings is known~\cite{liu2021variational}. The ordering affects $M$ through $D_x$, $n_P$ and the density of the Walsh--Hadamard transforms.

The normalized 1-norm $\sum_k|\alpha_k|/\lambda_{\max}(K)$, which equals the block-encoding normalization $\widehat\alpha$ for $\Lambda_K=\lambda_{\max}(K)$, grows from 4.6 at $n=5$ to 72 at $n=10$. Since the figure of merit $\sum_k|\alpha_k|/\lambda_{\min}(K)$ is proportional to the normalized 1-norm by a factor equal to the condition number, the query cost is governed by a quantity 4.6 to 72 times larger than the condition number for these meshes. Since $\lambda_{\max}(K)$ is generally not available without an eigenvalue computation, two computable bounds were evaluated: the Gershgorin bound $\Lambda_{\mathrm G}=\max_i\sum_j|K_{ij}|$ and the element bound $\Lambda_{\mathrm{el}}=\max_i\sum_{e\ni i}\lambda_{\max}(K_e)$, which follows from $K\preceq\sum_e\lambda_{\max}(K_e)L_e^\top L_e$ with the diagonal matrix $\sum_e\lambda_{\max}(K_e)L_e^\top L_e$~\cite{Fried:1973a}. The Gershgorin and element bounds exceed $\lambda_{\max}(K)$ by factors of 1.41--1.60 and 1.86--3.10, respectively (Table~\ref{tab:phase-ubracket}). A third computable bound is the 1-norm itself, $\Lambda_K=\sum_k|\alpha_k|\ge\|K\|_2$, for which $\widehat\alpha=1$, i.e., $U_K$ encodes $\widehat K$ without rescaling. The effect of the choice of $\Lambda_K$ on the query count is quantified in Section~\ref{sec:resources}.

The partition used by the PHASE implementation is randomized. To quantify the resulting variability, the decomposition was repeated for 20 partitions per mesh for $n=7$--$10$ (ranges reported in Table~\ref{tab:phase-ubracket}). The register size varies at $n=8$--$10$ ($n_P=9$--$10$, $10$--$11$ and $11$--$12$), $M$ varies by a factor of up to 4 at $n=10$, and $\sum_k|\alpha_k|/\lambda_{\max}$ by up to 45\%. The bound of Eq.~\eqref{eq:phase-term-bound} is attained to within 78--100\% for all partitions.

\begin{figure}
\centering
\includegraphics[width=0.6\textwidth]{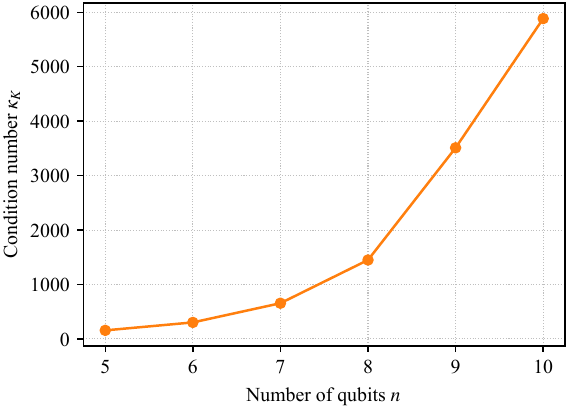}
\caption{Condition number of the U-bracket stiffness matrices.}
\label{UBracket_Kappa}
\end{figure}

Figure~\ref{UBracket_Kappa} shows the condition numbers for the six meshes. The condition number increases from 157.5 at $n=5$ to 5884.4 at $n=10$, and $\kappa_K/N$ stays between 4.7 and 6.9, consistent with the growth $\kappa_K=\mathcal{O}(h^{-2})=\mathcal{O}(N)$ expected for second-order elliptic problems on quasi-uniform two-dimensional meshes~\cite{Fried:1973a}.

\subsection{Cost of emulating Hamiltonian simulation}
\label{sec:ham-sim-results}

Emulating the circuits of a complete traversal at the gate level is limited first by the number of qubits. For the U-bracket meshes, the block encoding of the Hamiltonian together with the qubits of the QSP evolution, acts on $n_P+a+6=20$--$39$ qubits without the registers of the alias sampling and on $n_P+2a+2\mu+7=106$--$181$ qubits with them. A statevector emulation would require $2^{20}$ to $2^{39}$ complex amplitudes (about 17~MB to 8.8~TB) even for the smaller count. In addition, the number of calls per step grows with $\alpha_s|t_j|$, and the expected number of calls of a traversal is of order $10^5$ to $10^8$. To illustrate the cost on problems small enough to emulate, the remainder of this section times a single evolution step on the one-dimensional heat problem.

In this section, we study the computational performance of the simulation methods discussed above for computing the matrix exponential, $\exp(-iH(s)t)$. The test problem is the one-dimensional heat problem shown in Eq.~\eqref{strongFormHeatEqn}. The domain is discretized with $n=1$--$4$ qubits (the Hamiltonian $H(s)$ acts on $n+2$ qubits). The stiffness matrix is normalized as $\widehat K=K/\lambda_{\max}(K)$. A single evolution step near the end of the traversal is considered by setting $s=0.999$, $t=x/\Delta(s)$ with $x=2.32132$, the mean of $\Delta(s_j)|t_j|$ in the randomized traversal (see Section~\ref{sec:raqc-workflow}). The accuracy of a circuit $\widetilde U$ is measured by the error $\big\|\widetilde U-e^{-iH(s)t}\big\|_2$ with respect to the classically evaluated exponential.

For the heat problem, the PHASE representation of $K$ coincides with its direct Pauli decomposition and has $M=2^n$ terms, and the QSP circuit acts on 8, 10, 12 and 14 qubits for $n=1$--$4$. With $\delta=10^{-2}$ in Eq.~\eqref{eq:qsp-degree}, which bounds the error of the amplified circuit by $2\delta$, QSP requires 45, 117, 408 and 1674 calls. The Lie--Trotter formula requires $r=1$, 430, 1002 and 5681 Trotter steps for an accuracy of $10^{-2}$, i.e., $1.6\times10^6$ Pauli rotations at $n=4$.

\begin{figure}
\centering
\includegraphics[width=\textwidth,trim=0 36bp 0 0,clip]{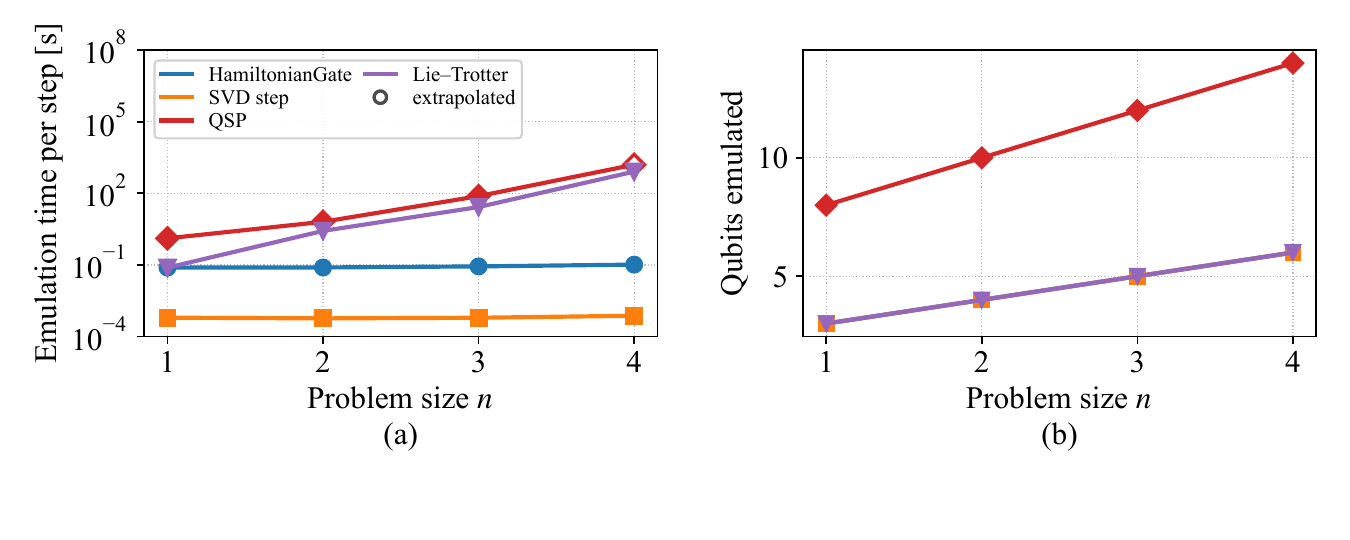}
\caption{Classical emulation of one evolution step of the heat problem ($s=0.999$, $x=2.32132$, accuracy $10^{-2}$): (a)~wall-clock time per step, open markers extrapolated from the measured time per call; (b)~number of qubits emulated.}
\label{fig:hamsim-cost}
\end{figure}

Figure~\ref{fig:hamsim-cost} shows the classical cost of emulating the step with a target accuracy of $10^{-2}$ for QSP and for Lie--Trotter. The times include circuit construction, phase-angle computation, transpilation and statevector simulation, measured on one laptop (Apple M1 Max, 64~GB). For the larger QSP and Lie--Trotter circuits, most of the time is spent in transpilation, and the memory is dominated by the transpiled circuit rather than by the statevector. The measured times therefore characterize the entire emulation toolchain, whereas the qubit count discussed above is the limitation of the simulation methods. Compared to the \texttt{HamiltonianGate} and the SVD-based update, the circuit-level methods are slower by orders of magnitude and their cost grows with $n$. QSP took 76~s and 2.6~GB of memory at $n=3$; at $n=4$, the step is estimated at 0.44~h and 48~GB. The Lie--Trotter step took 27~s at $n=3$ and 812~s with 15.5~GB at $n=4$. Each timed QSP step was checked against the classically evaluated exponential on a random input state: the error was at most $1.5\times10^{-4}$ for $\delta=10^{-2}$ and $1.4\times10^{-11}$ for $\delta=10^{-6}$. The emulations of Section~\ref{sec:ubracket-accuracy} therefore evaluate the exponential classically.

\subsection{Accuracy of RAQC for the U-bracket problem}
\label{sec:ubracket-accuracy}

\begin{figure} 
\centering
\includegraphics[width=0.99\textwidth]{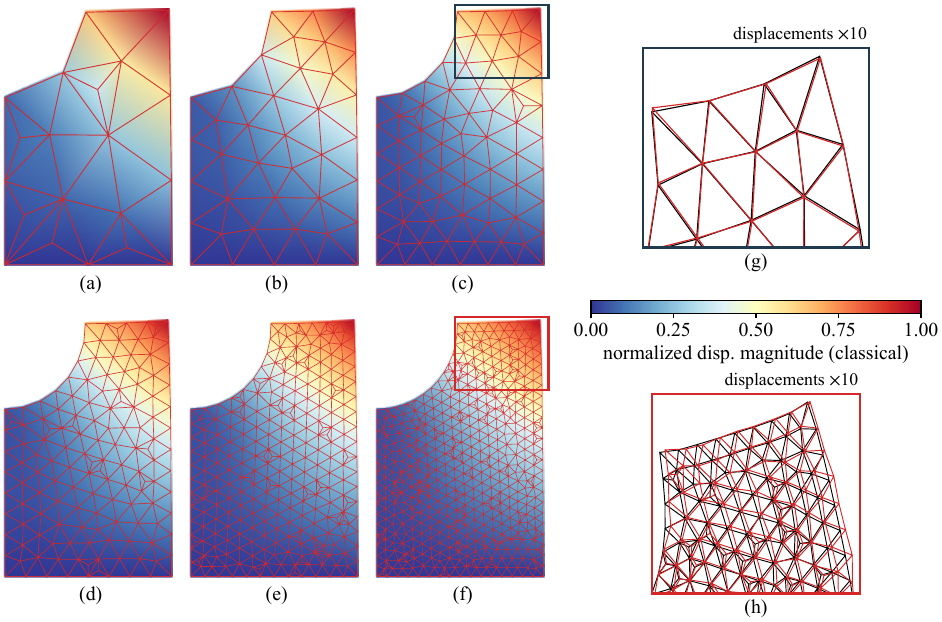}
\caption{Displacement fields of the U-bracket for $n=5$--$10$, (a)--(f): classical solution (contours of the normalized displacement magnitude on the deformed mesh) and RAQC-FEM prediction (red wireframe), at true scale. (g)--(h)~Close-ups of the regions boxed in (c) and (f), with displacements magnified ten times (classical: black).}
\label{UBracket_Displacements}
\end{figure}

Figure~\ref{UBracket_Displacements} compares the displacement fields obtained with RAQC-FEM with the classical finite element solutions. For each mesh, it shows the Qiskit trajectory whose error is closest to the median error of the 10,000 SVD-based trajectories (these trajectories lie between the 38th and 62nd percentiles). The quantum state determines only the direction of the solution, $\tilde u\approx K^{-1}f/\|K^{-1}f\|_2$. For the figure, $\tilde u$ is scaled to physical units with the norm of the classical solution,
\begin{equation}
    u_{\mathrm{RAQC}}=c_{\mathrm{ex}} \,\tilde u; \quad c_{\mathrm{ex}}=\frac{\|K^{-1}f\|_2}{\|\tilde u\|_2}.
    \label{eq:disp-scale}
\end{equation}
The resulting fields differ from the classical ones by 4.1--7.2\% in relative norm. At a maximum displacement of 33--41~mm (41~mm for the finest mesh), this difference is barely visible at true scale. The close-ups in Figs.~\ref{UBracket_Displacements}(g)--(h) magnify the displacements ten times to make the discrepancy visible.

Equation~\eqref{eq:disp-scale} uses the classical solution and serves only to compare the fields. In a quantum workflow, $\tilde u$ must first be extracted from the quantum state, which requires $\Omega(N)$ measurements~\cite{aaronson2015read}, and its scale must be obtained otherwise. Two estimates need only $K$, $f$ and $\tilde u$: $c_{\mathrm{res}}=\|f\|_2/\|K\tilde u\|_2$, which matches the norm of the residual, and $c_{\mathrm{en}}=f^\top\tilde u/(\tilde u^\top K\tilde u)$, which minimizes the error in the energy norm. Each costs one sparse matrix--vector product. Both, however, depend on $K\tilde u$, which amplifies the error $\tilde u-|u\rangle$ in the high-eigenvalue modes of $K$. Over the SVD-based trajectories, the median amplification $\|K(\tilde u-|u\rangle)\|_2/\|K|u\rangle\|_2$ grows from 0.32 at $n=5$ to 5.5 at $n=10$ and exceeds unity for $n\ge7$. Accordingly, the median of $c_{\mathrm{res}}$ underestimates the scale $c_{\mathrm{ex}}$ by 5\% at $n=5$, 22\% at $n=6$ and 82\% at $n=10$, and that of $c_{\mathrm{en}}$ by 1.1\% at $n=5$, 6.3\% at $n=7$, 24\% at $n=8$ and 41\% at $n=10$. The scale therefore cannot be recovered cheaply from $\tilde u$ beyond the smallest meshes and requires a separate quantum estimate of the displacement magnitude, e.g., by amplitude estimation~\cite{brassard2002amplitude} or its variable-time version~\cite{chakraborty2018}, or output quantities that do not depend on the displacement magnitude (e.g., ratios of displacements).

\begin{figure} 
\centering
\includegraphics[width=0.9\textwidth]{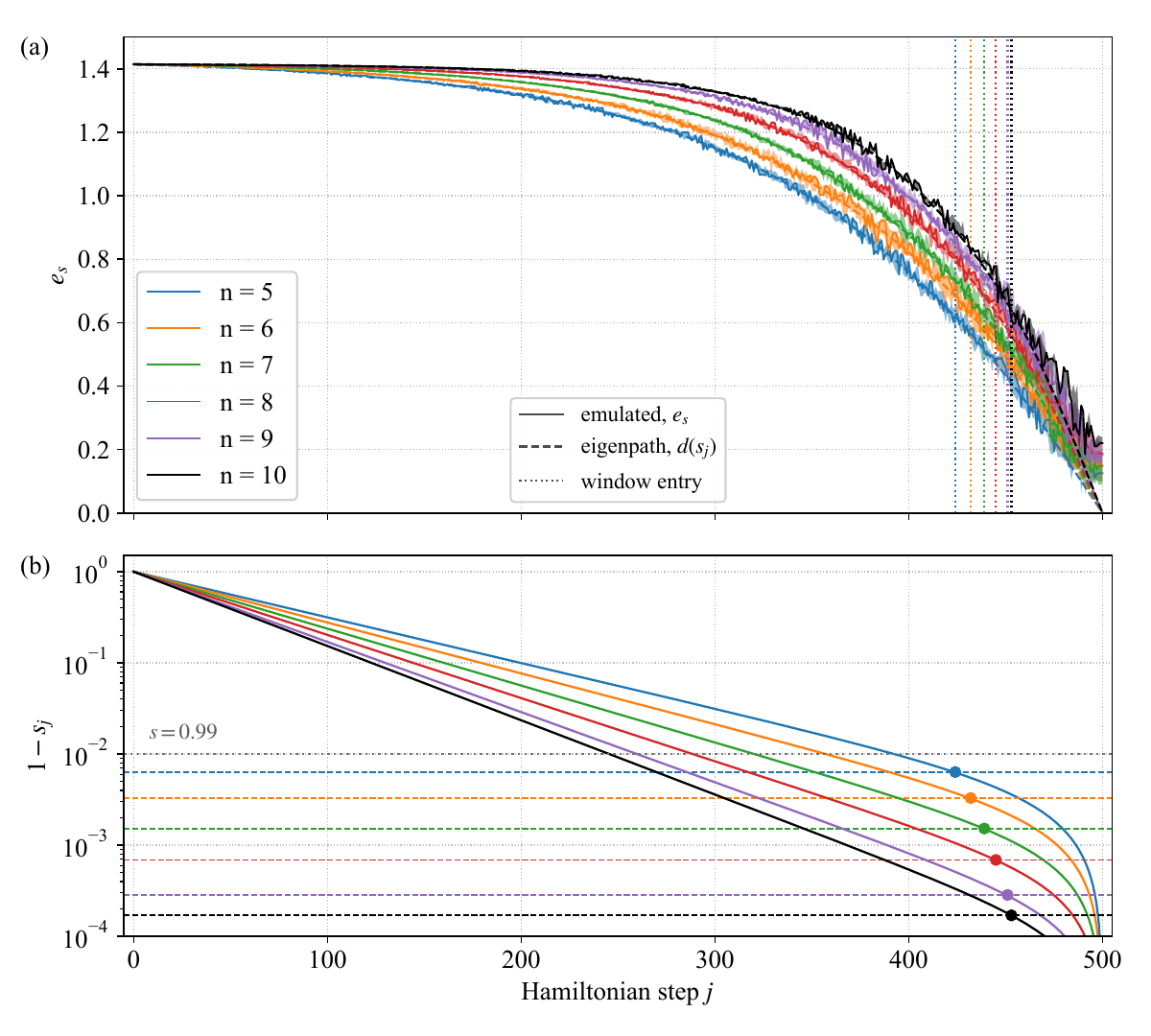}
\caption{(a)~State error $e_s$ of the intermediate states $|\psi_j\rangle$ with respect to $|\bar y\rangle$ ($q=500$): representative Qiskit trajectory (line), range of the Qiskit trajectories (band), distance of the eigenpath state $|y(s_j)\rangle$ from $|\bar y\rangle$ (dashed), and entry into the window $1-s\le1/\kappa_{\mathrm{RAQC}}$ (dotted vertical). (b)~Schedule $1-s_j$ versus step $j$, with $1/\kappa_{\mathrm{RAQC}}$ (dashed), entry into the window (dots) and $s=0.99$ (dotted).}
\label{UBracket_Error_Evolution}
\end{figure}

Figure~\ref{UBracket_Error_Evolution}a shows the error of the intermediate states along the Qiskit trajectory whose final error is closest to the median of the SVD-based trajectories, together with the distance of the eigenpath state $|y(s_j)\rangle$ from $|\bar y\rangle$. The error starts at $\sqrt2$, since $|y(0)\rangle$ is orthogonal to $|\bar y\rangle$, and follows the eigenpath closely (mean deviation 0.009--0.013). The eigenpath turns toward the solution only once $1-s=\mathcal{O}(1/\kappa_{\mathrm{RAQC}})$: its distance from $|\bar y\rangle$ reaches 0.5 at $(1-s)\,\kappa_{\mathrm{RAQC}}=0.70$--$0.73$ for all six meshes, and the emulated error at $0.63$--$0.75$. At the last step, the eigenpath distance vanishes, while the emulated error retains the finite-step error; the step-to-step fluctuations reflect the random $t_j$. As $\kappa_{\mathrm{RAQC}}$ grows, the window $1-s\le1/\kappa_{\mathrm{RAQC}}$ narrows (Fig.~\ref{UBracket_Error_Evolution}b). Because it has an approximately fixed length in $v$, whereas $v_b-v_a$ grows logarithmically with $\kappa_{\mathrm{RAQC}}$, the schedule enters it later (step 424 at $n=5$, step 453 at $n=10$) and spends fewer steps in it (77 and 48).

\begin{figure} 
\centering
\includegraphics[width=0.99\textwidth,trim=0 20bp 0 0,clip]{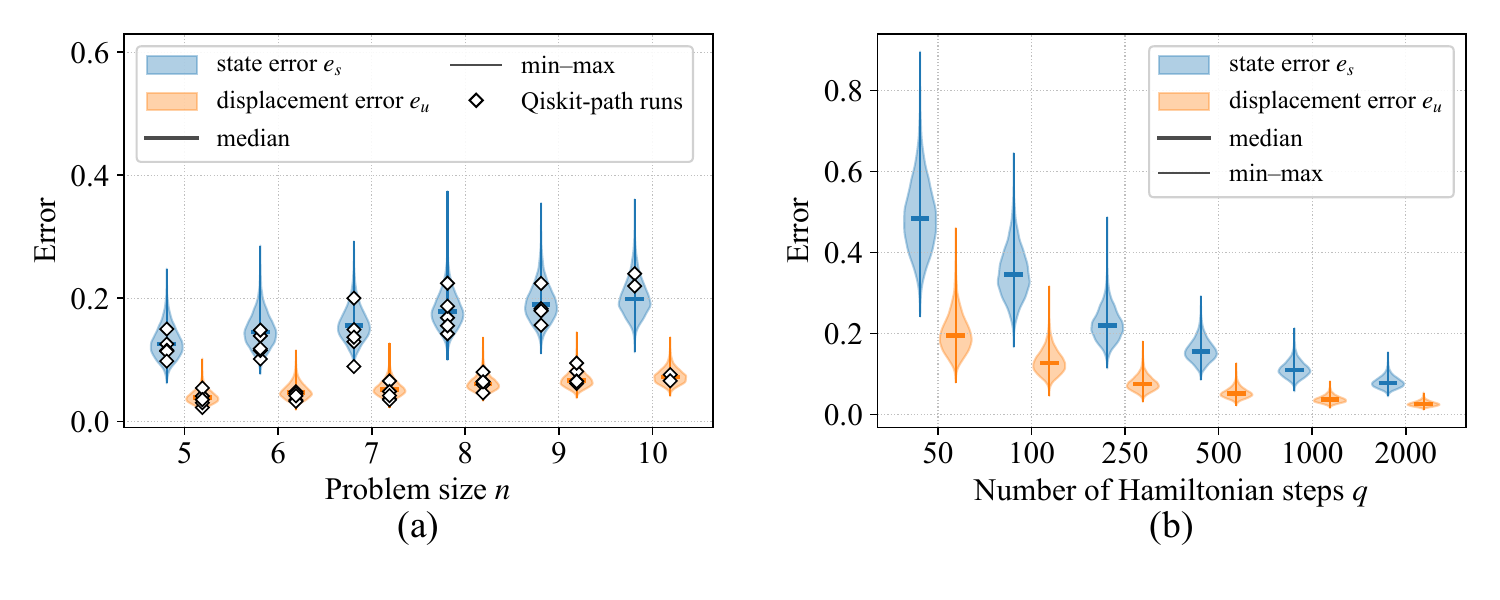}
\caption{Distributions of the state error $e_s$ (blue) and the displacement error $e_u$ (orange) over $10^4$ SVD-based trajectories: (a)~versus $n$ at $q=500$, with the Qiskit trajectories (diamonds); (b)~versus $q$ at $n=7$. Violins: kernel density estimates; thick bars: medians; thin lines: minimum to maximum.}
\label{UBracket_Error_vs_Size_Steps}
\end{figure}

Figure~\ref{UBracket_Error_vs_Size_Steps} shows the distributions of the state and displacement errors over the SVD-based trajectories for each mesh at $q=500$ (Fig.~\ref{UBracket_Error_vs_Size_Steps}a) and for each step count at $n=7$ (Fig.~\ref{UBracket_Error_vs_Size_Steps}b). The Qiskit trajectories fall within these distributions. The median displacement error increases from 3.9\% at $n=5$ to 7.2\% at $n=10$, and the median state error from 0.126 to 0.199. Table~\ref{tab:raqc-steps} lists two lower bounds on the fidelity of the averaged channel with $|y(1)\rangle$: the closed-form bound (Section~\ref{sec:raqc-workflow}) and the tighter overlap-product bound~\cite{jennings2023efficient}
\begin{equation}
    F_{\mathrm{ch}}\ \ge\ \prod_{j=1}^{q}\big|\langle y(s_{j-1})|y(s_j)\rangle\big|^2,
    \qquad s_0=0,\ s_q=1,
    \label{eq:overlap-bound}
\end{equation}
the probability that a state on the eigenpath remains on it through ideal projections at the $q$ interpolation points. This bound holds when the dephasing in each step is exact and $\Delta(s_j)$ does not exceed the gap of $H(s_j)$. At $q=500$, the closed-form bound decreases from 0.876 at $n=5$ to 0.704 at $n=10$ and the overlap-product bound from 0.983 to 0.958. The mean fidelity agrees with the latter to within 1.1 standard errors at every $n$. The decrease in fidelity with $n$ is expected at fixed $q$. Since $(1-x)^q\ge1-qx$, the closed-form infidelity bound satisfies
\begin{equation}
    1-\Big(1-\frac{(v_b-v_a)^2}{q^2}\Big)^{q}\le\frac{(v_b-v_a)^2}{q}.
    \label{eq:infidelity-bound}
\end{equation}
The measured infidelity also follows this dependence. While $1-\bar F$ increases by a factor of 2.4 from $n=5$ to $n=10$, the ratio $(1-\bar F)\,q/(v_b-v_a)^2$ stays between 0.12 and 0.14 for all six meshes.

Each run in the simulation set is a single trajectory, and therefore, its error is a random variable whose distribution is set by the sampling of the evolution times. The spread observed in Fig.~\ref{UBracket_Error_vs_Size_Steps}a is due to this sampling variability. Ninety percent of the trajectories have displacement errors between 2.4\% and 5.9\% at $n=5$, and between 5.5\% and 9.6\% at $n=10$. The fraction of trajectories with a state error above 0.2 rises from 0.8\% at $n=5$ to 49\% at $n=10$, so a single trajectory at the larger meshes has a substantial probability of an error well above the median.

At $n=7$, the median displacement error decreases from 19.5\% at $q=50$ to 2.6\% at $q=2000$, the mean fidelity increases from 0.771 to 0.993, and the spread decreases. The infidelity decreases as $1/q$, as indicated by Eq.~\eqref{eq:infidelity-bound}, and $(1-\bar F)\,q$ changes only from 11.4 to 13.1 over this range. The mean fidelity agrees with the overlap-product bound to within 2.6 standard errors, whereas the closed-form bound is far from being tight at small values of $q$ (0.12 at $q=50$). The step counts $q=50$ and $100$ are below the value prescribed by Eq.~\eqref{eq:raqc-steps} for $n=7$, $q=112$, which guarantees a fidelity of $0.39$; at these step counts, the measured mean fidelities are 0.77 and 0.88.

We note that the emulations performed contain no Hamiltonian simulation error, and each step realizes the exact dephasing. The mean fidelity coincides with the overlap-product bound, i.e., with the loss of an ideal sequence of projections onto the eigenpath at the $q$ interpolation points. On average, the randomization of $t_j$ adds no measurable loss but determines the spread of individual trajectories about the channel output. Since each step realizes the projection channel exactly, the overlap-product bound accounts only for the population that remains on the eigenpath throughout; its agreement with the mean fidelity shows that population leaving the eigenpath does not return to it in measurable amounts. The error is therefore set by the number of steps and, through $v_b-v_a$, by $\kappa_{\mathrm{RAQC}}$. Higher accuracy requires a larger $q$, at an expected total evolution time proportional to $q$.

\subsection{Resource estimates for fault-tolerant execution}
\label{sec:resources}

This section combines the query bound of Section~\ref{sec:raqc-workflow}, the gate cost per call of Section~\ref{sec:raqc-block-encoding} and the PHASE representations of Section~\ref{sec:phase-ubracket} into resource estimates. The estimates are at the logical level, quantifying numbers of calls, logical qubits and T gates. They refer to the preparation of one solution state, with $\Lambda_K=\lambda_{\max}(K)$ and the PHASE representation $K_P$. The read-out of the full displacement field or estimating its norm requires repeated preparations of this state and is not included in the resource estimates.

The accuracy $\epsilon$ bounds the trace-norm distance between the output state $\rho$ of the algorithm and the ideal final state, $\|\rho-|\bar y\rangle\langle\bar y|\|_1\le\epsilon$. Since $\tfrac12\|\rho-|\bar y\rangle\langle\bar y|\|_1\ge1-\langle\bar y|\rho|\bar y\rangle$, it guarantees the fidelity $F\ge1-\epsilon/2$. The accuracy $\epsilon=10^{-2}$ is used throughout; it guarantees $F\ge0.995$.

For a single attempt of the complete algorithm, Ref.~\cite{jennings2023efficient} bounds the expected number of calls to the block encoding of the stiffness matrix, $U_K$, by
\begin{equation}
    \begin{split}
    Q^*={}&\frac{1741\,\widehat\alpha\,e}{500}\sqrt{\kappa_{\mathrm{RAQC}}^2+1}\left[\Big(\frac{133}{125}+\frac{4}{25\kappa_{\mathrm{RAQC}}^{1/3}}\Big)\pi\log(2\kappa_{\mathrm{RAQC}}+3)+1\right]\\
    &+\frac{351}{50}\log^2(2\kappa_{\mathrm{RAQC}}+3)\left[\log\frac{451\log^2(2\kappa_{\mathrm{RAQC}}+3)}{\epsilon}+1\right]
    +\widehat\alpha\,\kappa_{\mathrm{RAQC}}\log\frac{32}{\epsilon}
    \end{split}
    \label{eq:res-Qstar}
\end{equation}
An attempt succeeds with probability at least $0.39-0.201\epsilon$, hence the expected number of calls including repetitions is at most $Q=Q^*/(0.39-0.201\epsilon)$. The first term is the expected evolution time of the traversal, the second the accuracy terms of the Hamiltonian simulation steps, and the third the filtering. For comparison with the emulated runs, the expected number of calls of a traversal with a given schedule $\{s_j\}$ is bounded by~\cite{jennings2023efficient}
\begin{equation}
    Q_{\mathrm{trav}}(q)=\sum_{j=1}^{q}3\left[\frac e2\,\alpha_{s_j}\,\frac{2.32132}{\Delta(s_j)}+\log\frac{2c}{\delta}+1\right],
    \label{eq:res-Qtrav}
\end{equation}
where $\langle|t_j|\rangle=2.32132/\Delta(s_j)$, the per-step simulation accuracy is $\delta=0.0629\,\epsilon/(4.1\,q)$, $c=1.478$ as stated in Eq.~\eqref{eq:qsp-degree}, and the last term rounds up the number of calls in each step. At $q=500$, the sum $\sum_j2.32132/\Delta(s_j)$ in the first term agrees with the mean total evolution time $\sum_j|t_j|$ of the emulated trajectories to within 1.7 standard errors for every mesh, so the cost model and the emulations use the same evolution times.

\begin{figure}
\centering
\includegraphics[width=\textwidth,trim=0 25bp 0 0,clip]{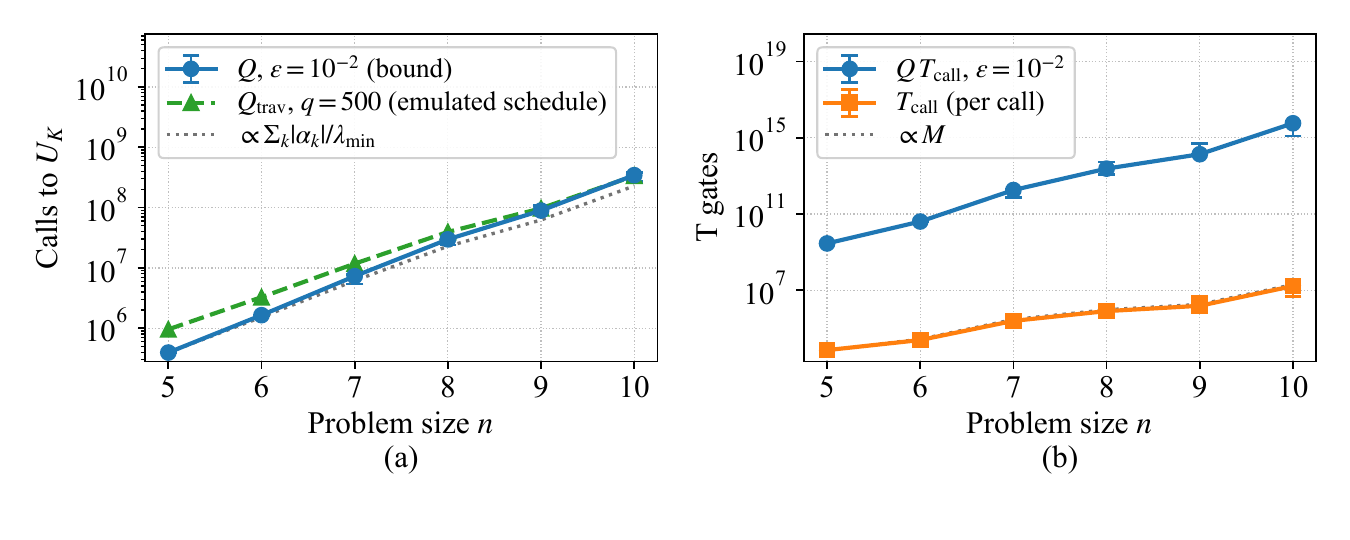}
\caption{Logical resource estimates for one solution state of the U-bracket problem ($K_P$, $\Lambda_K=\lambda_{\max}(K)$, $\epsilon=10^{-2}$). (a)~Expected number of calls to $U_K$: $Q$ (Eq.~\eqref{eq:res-Qstar}) and $Q_{\mathrm{trav}}(500)$ for the emulated schedule (Eq.~\eqref{eq:res-Qtrav}). (b)~T-count per call, $T_{\mathrm{call}}$ (Eq.~\eqref{eq:be-Tcall}), and per run, $Q\,T_{\mathrm{call}}$. Error bars: range over 20 random partitions ($n\ge7$); dotted lines: $\sum_k|\alpha_k|/\lambda_{\min}(K)$ in (a) and $M$ in (b), scaled to the data at $n=5$.}
\label{UBracket_Resources}
\end{figure}

Figure~\ref{UBracket_Resources}a shows the number of calls as a function of the problem size. The expected number of calls grows from $3.95\times10^5$ at $n=5$ to $3.45\times10^8$ at $n=10$. The first term of Eq.~\eqref{eq:res-Qstar} that corresponds to the traversal evolution time accounts for 94--97\% of the theoretical estimate, $Q^*$. Tightening the accuracy to $\epsilon=10^{-10}$ increases $Q$ by 5--11\%. With the computable bounds $\Lambda_{\mathrm G}$, $\Lambda_{\mathrm{el}}$ or $\sum_k|\alpha_k|$ in place of $\lambda_{\max}(K)$, $Q$ increases by factors of 1.04 to 1.42, through the logarithmic factors. By contrast, replacing $\lambda_{\min}(K)$ by a lower bound that is smaller by a factor of 2 or 10 increases $Q$ by factors of 2.14--2.19 or 12.3--13.2, respectively. The load state is prepared $4Q$ times per run (Section~\ref{sec:raqc-block-encoding}): $1.58\times10^6$ times at $n=5$ and $1.38\times10^9$ times at $n=10$.

The emulated traversals used $q=500$ steps, which are 2.6 to 6.8 times the step count of Eq.~\eqref{eq:raqc-steps}. The expected cost, $Q_{\mathrm{trav}}(500)$, is 2.42$\times$, 1.09$\times$ and 0.977$\times$ the theoretical bound $Q$ for $n=5$, $n=9$ and $n=10$, respectively at $\epsilon=10^{-2}$. The ratio decreases with $n$ because the number of steps is fixed, whereas the prescribed step count grows as $\mathcal{O}\big(\log^2\kappa_{\mathrm{RAQC}}\big)$. The number of steps required to retain accuracy would need to be increased with denser meshes.

The load vectors of the U-bracket problem have $d=2$--$9$ nonzero entries of equal value, and $|f\rangle$ is a uniform superposition over $d$ basis states. The load state is prepared by a circuit that creates a uniform superposition over $d$ states on $\lceil\log_2d\rceil$ qubits and maps these states to the loaded degrees of freedom with CNOT gates and multi-controlled NOT gates built from logical-AND gates~\cite{babbush2018encoding}. For every mesh, $T_f$ is at most 18 T gates and three synthesized rotations. The rotation accuracy $\epsilon_r=(\epsilon/10)/(RQ)$ and the amplitude precision $\mu=\lceil\log_2(10Q/\epsilon)\rceil+\lceil\log_2M\rceil$ are set by allotting $10\%$ of the error to each, where $R$ is the number of synthesized rotations per call.
 At $\epsilon=10^{-2}$, this choice results in $\mu=38$--60 and $T_{\mathrm{rot}}=92$--124 for the meshes. This budget choice has limited sensitivity: varying $\mu$ between 10 and 60 and $\epsilon_r$ between $10^{-6}$ and $10^{-15}$ changes $T_{\mathrm{call}}$ by at most 8\% at $n=5$ and 0.3\% for $n\ge7$.

Figure~\ref{UBracket_Resources}b shows the variation of the number of T gates as a function of problem size. The T-count per call grows from $7.24\times10^3$ at $n=5$ to $1.66\times10^7$ at $n=10$ and is dominated by the LCU over the Pauli terms: its leading term $12M$ accounts for 85\% of $T_{\mathrm{call}}$ at $n=5$ and more than 99.4\% for $n\ge7$. In contrast, the load state preparation contributes at most 1.7\% ($n=6$) and at most 0.1\% for $n\ge7$. The T-count of one run, $Q\,T_{\mathrm{call}}$, grows from $2.9\times10^9$ at $n=5$ to $5.7\times10^{15}$ at $n=10$.

The resource calculations above indicate that both factors of the total cost grow with the mesh size. The number of calls is controlled by $\sum_k|\alpha_k|/\lambda_{\min}(K)$, which grows faster than the condition number. The cost per call is controlled by the number of Pauli terms, which grows approximately as $N^2$ (Section~\ref{sec:phase-ubracket}). The cost per call is therefore not polylogarithmic in $N$ for these unstructured meshes. Between $n=5$ and $n=10$, the expected number of calls grows approximately as $N^{1.95}$, the T-count per call as $N^{2.2}$ and the T-count of one solution state as $N^{4.2}$ (ratios of the end values over a short range of $N$). The classical cost of a sparse direct solve grows as $N^{3/2}$ in two dimensions. Although T gates and floating-point operations are not directly comparable, the growth rates show that the cost of preparing one solution state grows faster with the mesh size than the cost of a classical solution.
The estimates characterize the implemented formulation and the LCU circuits discussed above. Whether structured block encodings that exploit the hierarchy of the PHASE representation can reduce the cost per call remains an open question.

\section{Limitations of the Study}
\label{sec:limitations}

The accuracy results were obtained by noiseless classical emulation in which each exponential $e^{-iH(s_j)t_j}$ is evaluated exactly. The study describes an idealized logical-level model of the traversal and does not address Hamiltonian simulation error, gate errors and effects of error correction. The traversal was emulated without eigenstate filtering, therefore the results do not carry accuracy guarantee $\epsilon$. $\Lambda_K$ was set to the exact $\lambda_{\max}(K)$, computed classically. The schedule and the padding constant also used the exact $\lambda_{\min}(K)$. A computable lower bound on $\lambda_{\min}(K)$ raises the expected number of calls approximately in proportion to its looseness, whereas setting the padding constant to that lower bound leaves the cost unchanged.

The quantum state determines only the direction of the displacement vector. Extracting its $N$ amplitudes requires $\Omega(N)$ measurements, and the two scale estimates computed from $K$, $f$ and $\tilde u$ accrue significant errors from $n=6$ and $n=8$, respectively, at the accuracy of the traversal. The cost of the readout and of recovering the norm of the displacements is not included in the resource estimates.

The resource estimates are at the logical level. They count calls to the block encoding, logical qubits and T gates for one solution state and one block-encoding construction without circuit optimization. They include the registers of the alias-sampling prepare operator but do not include the temporary ancillas of individual gates, the overhead of error correction or physical qubit counts. The resource estimates also depend on the partition used by PHASE, which changes the number of Pauli terms by up to a factor of 4 at $n=10$.

While the main outcomes of this study naturally extend to larger problems, the cost of the classical emulations limited the problem size to $n\le10$ ($N=1024$ free degrees of freedom). At $n=10$, one Qiskit trajectory took up to 8.5 hours. The study considers a two-dimensional geometry, discretized with meshes constructed to have exactly $2^n$ free degrees of freedom. Three-dimensional problems and non-homogeneous boundary conditions were not examined. We further note that the algorithms were not executed on quantum hardware, as the qubit size and depth combinations studied are beyond the capabilities of the current hardware for fault-tolerant execution.

\section{Conclusions}
\label{sec:conclusions}

This work presented RAQC-FEM, which connects a finite element discretization to a randomized adiabatic quantum linear solver through a block encoding defined by the PHASE Pauli representation of the stiffness matrix. The framework was assessed on a plane-stress elasticity problem on unstructured meshes by classical emulation of the randomized eigenpath traversal and by logical-level resource estimates for fault-tolerant execution.

PHASE was found to reproduce the stiffness matrices to machine precision. However, the number of Pauli terms grows approximately quadratically with the number of degrees of freedom for unstructured meshes. The Hamiltonian exponentials in the traversal were evaluated classically: a gate-level emulation of the block-encoded circuits requires registers of at least 20 to 39 qubits for these meshes, and single-step emulations of QSP and Lie--Trotter circuits on a small problem took orders of magnitude longer than the classical evaluation. Circuit-level emulation of complete traversals is therefore limited to the smallest problems.

The emulated traversal reproduced the displacement fields with errors of a few percent (median displacement errors of 3.9--7.2\% with 500 steps). The error is accounted for by the finite number of interpolation steps: the mean fidelity agreed with the overlap-product bound, and the randomization of the evolution times added no loss on average. The accuracy can therefore be controlled through the step count, with the infidelity decreasing approximately with the inverse of the step count.

At a fixed number of steps, the accuracy decreases with mesh refinement. The condition number grows approximately in proportion to the number of degrees of freedom, and the length of the interpolation schedule grows with $\log\kappa_{\mathrm{RAQC}}$. Retaining the accuracy therefore requires a number of steps that grows with refinement, as $\mathcal{O}(\log^2\kappa_{\mathrm{RAQC}})$. Individual runs scatter about this average behavior, and the scatter widens with refinement: at the finest mesh, about half of the trajectories had a state error larger than 0.2.

The resource estimates show that both factors of the fault-tolerant cost grow with the mesh size, and that both are set by the Pauli representation of the stiffness operator. The number of calls to the block encoding is governed by $\sum_k|\alpha_k|/\lambda_{\min}(K)$, which exceeds the condition number by a factor that grows with refinement, and the cost per call grows with the number of Pauli terms, and it is not polylogarithmic in $N$ for these unstructured meshes. For these problems, the representation of the stiffness operator, rather than the condition number alone, determines the cost. The power of finite element analysis for solid mechanics problems lies in its effective treatment of complex geometries. Therefore, development of effective discretization schemes that result in structured stiffness operators will be critical in establishing fast quantum algorithms.

\section*{CRediT authorship contribution statement}

\textbf{Tillman Philo:} Writing -- original draft, Software, Methodology, Investigation. \textbf{Abhishek Arora:} Software, Methodology, Investigation, Formal analysis, Conceptualization. \textbf{Caglar Oskay:} Writing -- review \& editing, Supervision, Project administration, Methodology, Funding acquisition, Formal analysis, Conceptualization.

\section*{Declaration of competing interest}

The authors declare that they have no known competing financial interests or personal relationships that could have appeared to influence the work reported in this paper.

\section*{Data availability}

The data and code underlying the results will be made available by the authors upon reasonable request.

\section*{Acknowledgments}

The authors gratefully acknowledge the funding support from the National Science Foundation, CMMI Division, Mechanics of Materials and Structures Program, United States of America (Award No: 2222404 and No: 2527249).

\bibliography{refs}

\end{document}